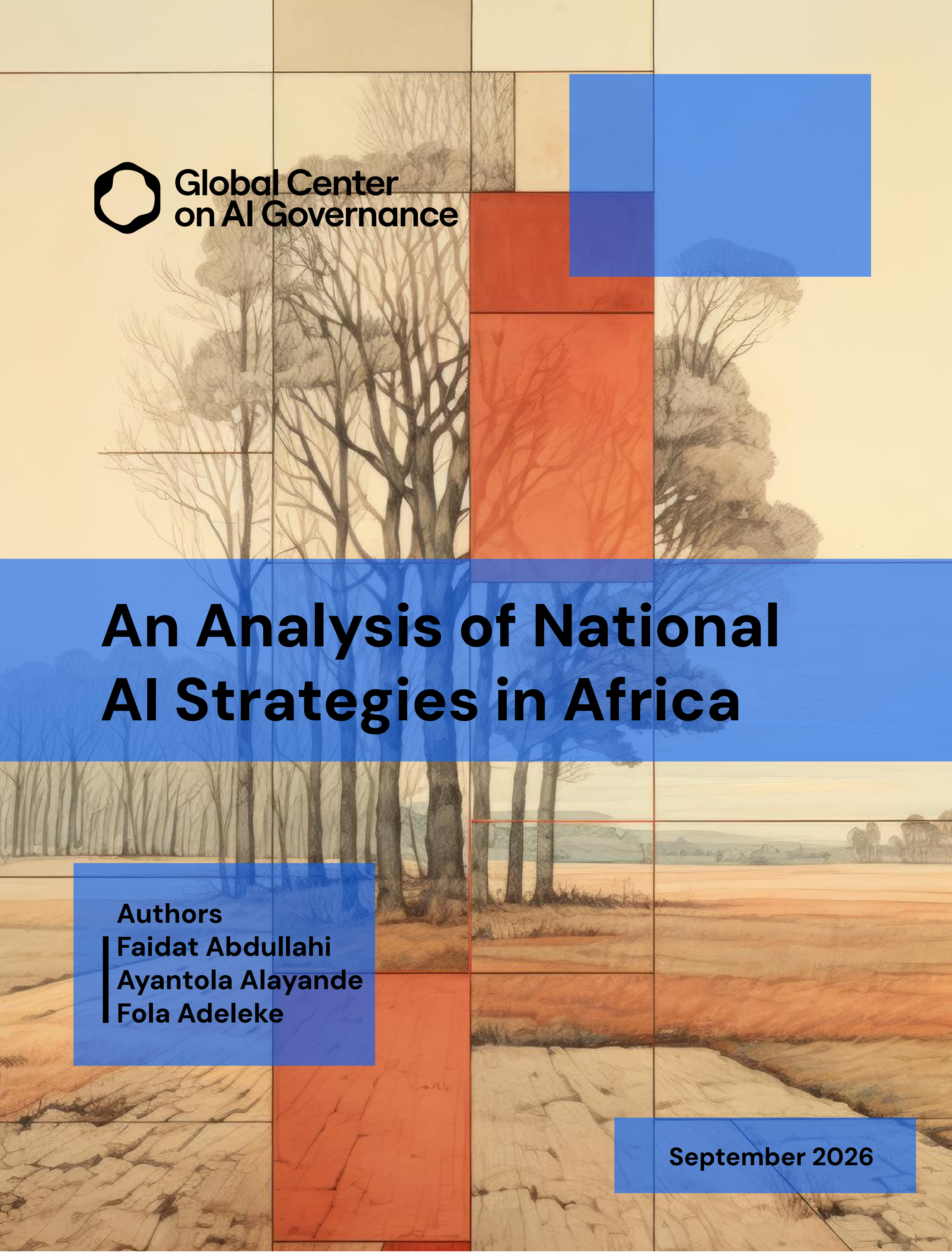

Global Center on AI Governance

# An Analysis of National AI Strategies in Africa

Authors
Faidat Abdullahi
Ayantola Alayande
Fola Adeleke

September 2026

AFRICAN OBSERVATORY ON RESPONSIBLE ARTIFICIAL INTELLIGENCE

ARTIFICIAL INTELLIGENCE FOR DEVELOPMENT

Global Research and Technology Development
Funded by UK Government

IDRC · CRDI

Canada

# Acknowledgements

This research was done under the African Observatory on Responsible AI, a flagship project of the Global Center on AI Governance(GCG).

The African Observatory on Responsible AI project is funded by Canada’s International Development Research Center(IDRC) and the UK government through its Global Research and Technology Development portfolio, part of the Artificial Intelligence for Development (AI4D) Programme under grant number 110124-006.

Some of the images used are licensed to Siende Joshua, the design and layout lead on this report.

# Table of Contents

# **Executive** Summary

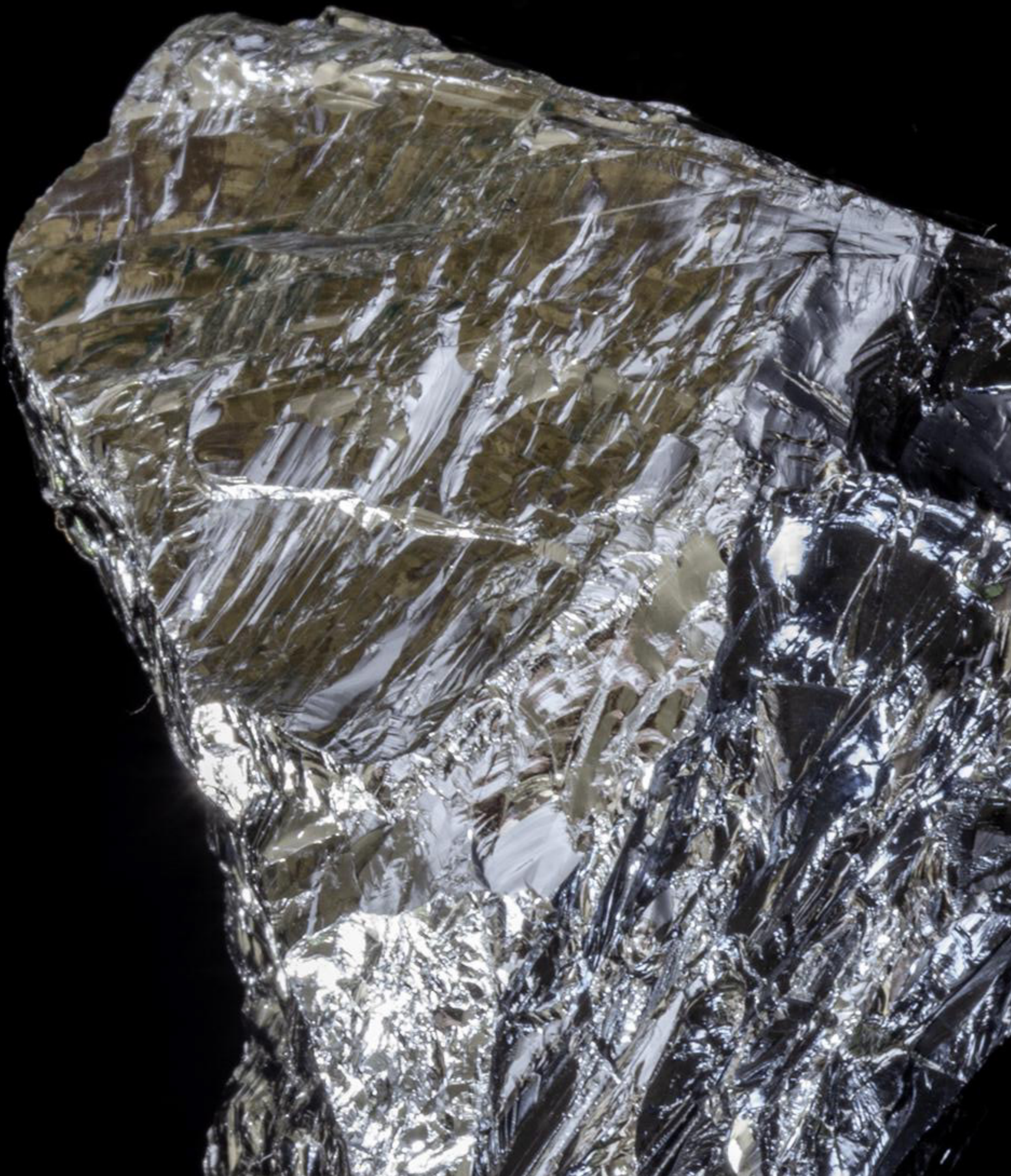

# Executive Summary

Africa is in the middle of an AI governance moment that will shape the continent’s economic and political trajectory for the next few decades. As a result, African governments are racing to create AI strategies to ensure the continent is a key participant in the AI revolution, and to harness AI to advance the continent’s socio-economic development. Several African countries have adopted national AI strategies, with some more in active drafting stages. This report explores the thematic priorities of 16 African countries that have adopted national AI strategies or have publicly available drafts. It focuses on how these countries frame national priorities, what commitments they make, and where gaps remain in implementation readiness; how far they respond to conditions such as infrastructure constraints and economic informality; and whether they include adequate provisions for equity and inclusion.

Findings across the strategies reveal five shared thematic priorities: data and digital infrastructure, economic development, research and innovation, governance and ethics, and human capital and education. Data and digital infrastructure is the dominant priority, accounting for the highest count in the frequency analysis of policy commitments across all 16 documents, followed by economic development, research and innovation, governance and ethics, and human capital and education. The differences between strategies are primarily in implementation readiness, the specificity of commitments, and the degree to which strategies are grounded in African structural conditions.

However, the strategies have not specified how these commitments would be implemented. Our analysis reveals a gap between AI ambitions and the structural readiness required for policy implementation. Proposed investments in connectivity and computing are frequently announced without comprehensive assessments of power supply stability, long-term maintenance costs, commercial affordability or verified domestic demand. This supply-side bias is also evident in economic development plans, which repeatedly operate on the assumption that expanding the domestic supply of AI systems will drive deployment, leading to resources being disproportionately directed towards start-ups and technology developers, while a policy gap remains regarding how these systems will be integrated into public institutions, smallholder enterprises and the informal sector.

The strategies also plan new research institutions and large-scale training targets but largely fail to define how research would move from prototypes to commercial deployment or align training targets with specific institutional and occupational demands. Partnerships with international organisations in the form of capital, compute and technical expertise are regularly mentioned, but the strategies rarely

# Executive Summary

stipulate what domestic institutions will retain from the collaboration in the form of data rights, knowledge transfer or infrastructure equity. Governance commitments have also converged on responsible AI principles, but binding obligations, enforcement mechanisms and accessible public remedies remain underdeveloped across the continent.

While equity and inclusion are prominent across the national strategies, they are not embedded in practical implementation frameworks. Underserved groups, including women, young people, persons with disabilities and rural communities, are often named as intended beneficiaries, and several strategies propose local-language datasets, regional innovation facilities or programmes intended to reach underserved areas. However, these forms of inclusion are not treated as a requirement in the design, financing and evaluation of policy commitments, and are usually just described as a way of broadening access to existing programmes with participation targets or beneficiary categories that do not resolve compounding structural barriers.

The broader implication of this analysis is that increased AI policy activity is not sufficient to fulfil economic ambitions and create lasting domestic AI capability that benefits the broader population. Countries may establish computing facilities, train large numbers of people and fund new research but remain vulnerably dependent on external interventions and fail to create sustained demand for the technologies produced. Furthermore, if AI adoption outpaces governance and inclusion frameworks, its benefits are likely to cluster around already connected firms and skilled workers while leaving marginalised populations exposed to systemic risks and with limited institutional power to seek redress.

*We recommend that governments publish specific implementation plans that assign institutional responsibility, financing, timelines and outcome indicators and integrate AI commitments into national budgeting and performance management systems. They should audit existing infrastructure and likely demand for AI before investing in new facilities and pursue regional sharing where these can provide more affordable access to computing capacity. Agricultural enterprises and community institutions should be funded to help smallholders, MSMEs and underserved populations adopt useful AI-enabled tools. Binding safeguards should apply to AI systems affecting rights, safety or access to essential services, supported by impact assessments, oversight and accessible routes to remedy. Finally, AI skilling programmes should be based on demonstrated labour-market and public-sector needs, distinguishing general literacy from occupational and specialist training, and measuring employment, earnings and other economic outcomes beyond participation metrics.*

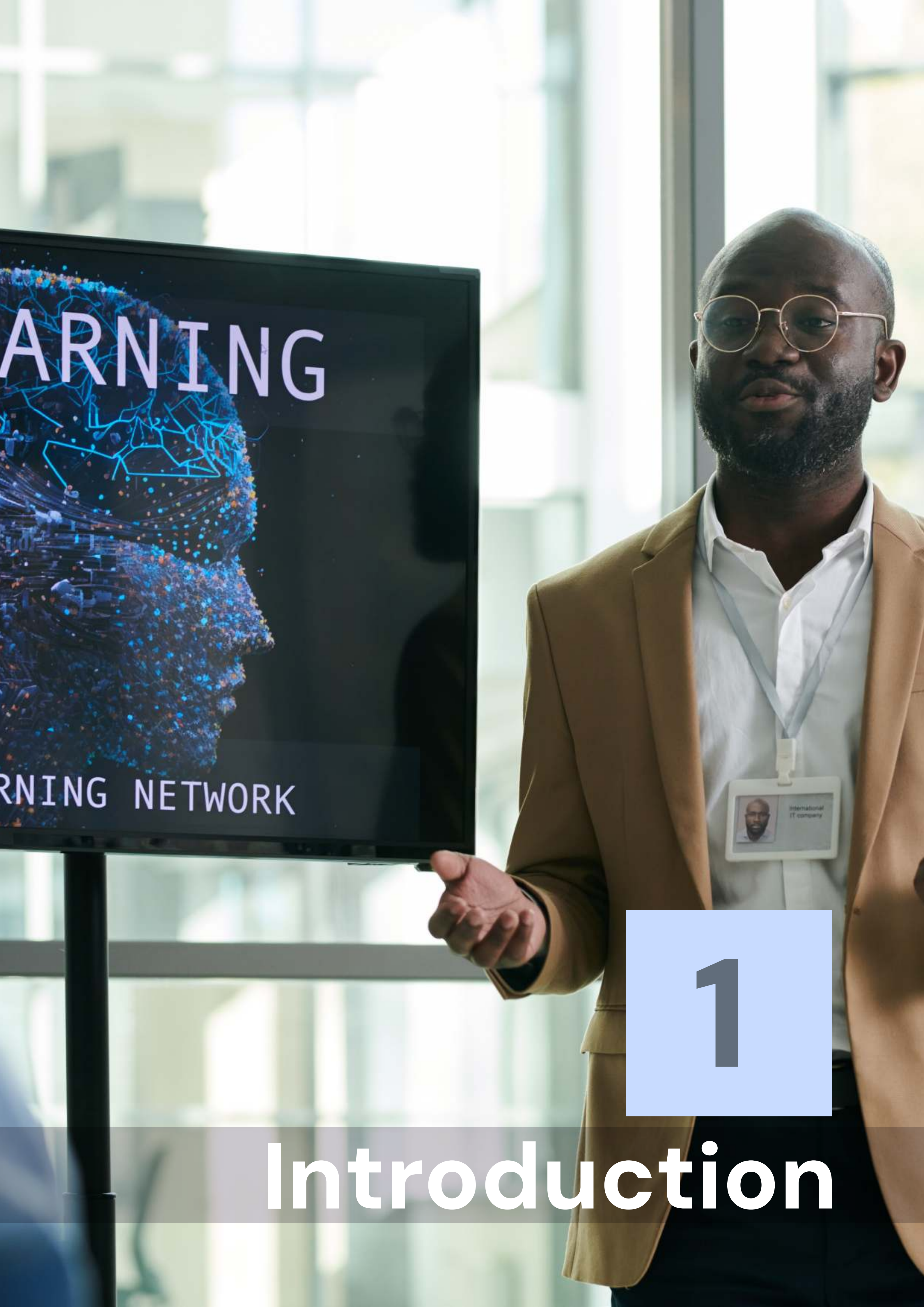

# 1 Introduction

## 1.1 Background: African AI Policy Landscape

As the governance of artificial intelligence (AI) becomes increasingly tied to geopolitical power, and the rapid growth of AI systems raises concerns about social and economic impacts, African countries are rapidly laying out national AI policy agendas. Mauritius was among the first on the continent to adopt a national AI strategy in 2018.[1] Since then, a growing number of countries have adopted AI strategies,[2] while the majority of countries have yet to develop national AI strategies. At the continental level, the African Union adopted a continental AI Strategy in 2024 that establishes a shared framework for member states which emphasises data sovereignty and the adaptation of AI systems to Africa’s context.[3] As of June 2026, 16 African countries have now adopted national AI strategies, with several others in active drafting stages (Figure 1 and Table 1).[4]

**Figure 1: National AI Policy Landscape in Africa — Status as of June 2026**

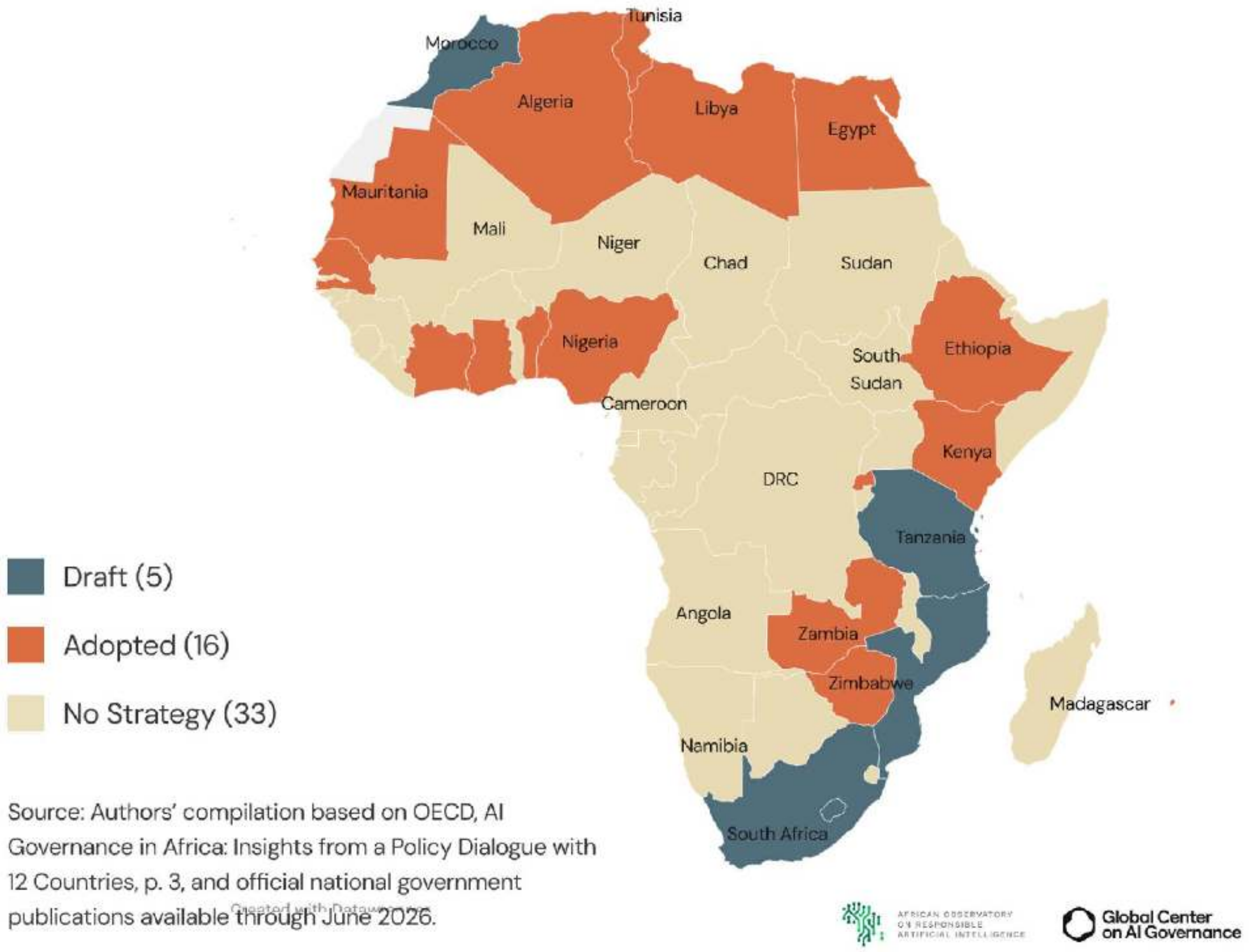

Source: Authors’ compilation based on OECD, AI Governance in Africa: Insights from a Policy Dialogue with 12 Countries, p. 3, and official national government publications available through June 2026.

[1] The Working Group on Artificial Intelligence, Government of Mauritius, Mauritius Artificial Intelligence Strategy. (2018) https://treasury.govmu.org/Documents/Strategies/Mauritius%20AI%20Strategy.pdf

[2] OECD, AI Governance in Africa: Insights from a Policy Dialogue with 12 Countries, (2026), https://www.oecd.org/content/dam/oecd/en/publications/reports/2026/04/oecd-artificial-intelligence-case-studies_71322177/strengthening-ai-governance-in-africa_812bb149/1ff55135-en.pdf

[3] African Union, Continental Artificial Intelligence Strategy: Harnessing AI for Africa’s Development and Prosperity (2024), 2–4, https://au.int/sites/default/files/documents/44004-doc-EN-_Continental_AI_Strategy_July_2024.pdf

[4] Authors’ compilation based on the national strategy documents and official government publications listed in Tables 1 and 2, updated through June 2026; OECD, AI Governance in Africa, 1, 3

**Table 1: National AI Strategy Status by Country**

| Status | Country (Year) |
| --- | --- |
| Adopted (16) | Mauritius (2018, updated 2026), Egypt (2021, updated 2025), Rwanda (2023), Tunisia (2022), Benin (2023), Senegal (2023), Algeria (2021), Ethiopia (2024), Mauritania (2025), Zambia (2024), Côte d'Ivoire (2025), Kenya (2025), Libya (2026), Nigeria (2025), Ghana (2026), Zimbabwe (2026) |
| Draft (5) | Morocco (2026), Mozambique (2026), South Africa* (2024), Lesotho (2025), Tanzania (2025) |
| No strategy (33) | Angola, Botswana, Burkina Faso, Burundi, Cabo Verde, Cameroon, Central African Republic, Chad, Comoros, Congo (Brazzaville), DRC, Djibouti, Equatorial Guinea, Eritrea, Eswatini, Gabon, Gambia, Guinea, Guinea-Bissau, Liberia, Madagascar, Malawi, Mali, Namibia, Niger, São Tomé & Príncipe, Seychelles, Sierra Leone, Somalia, South Sudan, Sudan, Togo, Uganda |

AFRICAN OBSERVATORY ON RESPONSIBLE ARTIFICIAL INTELLIGENCE

Global Center on AI Governance

*Source: Author’s compilation based on OECD, AI Governance in Africa, 3, and official national government publications available through June 2026.*

*South Africa released its AI policy draft in 2026, but it was withdrawn shortly after. This report’s analysis is based on South Africa’s 2024 National AI Policy Framework.

[5] For adopted instruments, the year refers to adoption or formal approval where identifiable; for drafts and policy frameworks, it refers to publication.

These policy activities are unfolding with an urgency to harness AI’s promised opportunities. A recent report from the African Development Bank (AfDB) projects that widespread AI adoption could drive a USD 1 trillion growth in Africa’s gross domestic product (GDP) by 2035 across key industries such as agriculture, healthcare, finance and manufacturing, generating between 35 and 40 million net new digitally enabled jobs.[6] As the continent faces the fastest workforce growth globally, with approximately 10–12 million young people entering the African labour market annually while only about 3 million formal wage positions being currently created,[7] AI is being positioned as a tool to close the employment gap, support economic development and connect Africa’s massive youth population to the global digital economy.

Realising this ambition, however, depends on building enabling conditions such as skills, infrastructure investment and data governance, which remain uneven and constrained across most of the continent.[8] Infrastructure, in particular, presents a primary challenge, with Africa accounting for approximately 0.6% of global data centre capacity and an even smaller share of the graphics processing unit (GPU) infrastructure required for AI development.[9] Essential prerequisites such as reliable electricity and fibre connectivity also remain unevenly distributed across the continent.

Data governance frameworks needed to ensure privacy, public trust and responsible use of sensitive data are also underdeveloped. More than 40 African countries have adopted data protection laws, but implementation and enforcement capacity varies significantly, with regulatory bodies at different stages of institutional development.[10] AI research and innovation on the continent are also uneven, with low researcher density, limited access to advanced compute and weak collaboration between universities, industry and the public sector.[11]

Across countries that have published AI strategies, policy commitment varies. Some countries have detailed implementation plans and measurable targets, while others articulate broad aspirations without specifying the mechanisms to support implementation. This report examines the gap between the ambitions reflected in African national AI strategies and the conditions required to implement the priorities and commitments set out.

---

[6] African Development Bank Group, Africa’s AI Productivity Gain: Pathways to Labour Efficiency, Economic Growth and Inclusive Transformation (2025), 11, https://www.afdb.org/en/documents/africas-ai-productivity-gain-pathways-labour-efficiency-economic-growth-and-inclusive-transformation

[7] P. Donohoe, ‘Building Skills, Creating Jobs, and Empowering Africa’s Future’, speech at the University of Ghana (16 March 2026), https://www.worldbank.org/en/news/speech/2026/03/16/building-skills-creating-jobs-and-empowering-africa-s-future

[8] African Development Bank Group, Africa’s AI Productivity Gain, 16

[9] African Actors of Data Center Association, The Economic Report: Data Centres in Africa (2026), 6, https://africadca.org/en/data-centres-in-africa-2026-the-economic-report

[10] See Data Protection Africa https://dataprotection.africa/

[11] OECD, AI Governance in Africa, 3

## 1.2 Purpose and Structure of the Report

As African governments set out their national AI strategies, the quality of the frameworks will determine whether AI delivers on its promised transformative potential or deepens existing inequalities. This report provides a thematic analysis of national AI strategies across 16 African countries, examining their content, priorities and commitments. It aims to understand the extent to which African national AI strategies target the continent’s national and regional development conditions and governance challenges by providing a detailed account of what African governments are collectively prioritising in their AI strategies and how well those priorities translate into commitments that are substantive, actionable and grounded in African realities.

**The report has five core objectives:**

1. To examine the processes behind strategy development, including authorship, institutional funding, external partnerships and the extent of public and stakeholder participation
2. To identify the dominant thematic priorities emerging across African national AI strategies
3. To assess whether the commitments in African AI strategies are specific, measurable and implementation-ready, or primarily aspirational
4. To evaluate how African AI strategies engage with equity and inclusion, including gender, digital access, marginalised communities and human rights
5. To assess the extent to which the strategies deal with Africa-specific conditions, including infrastructure constraints, economic informality, data scarcity and dependency on foreign AI systems

The report is structured as follows: Section 1 introduces the report. Section 2 examines the development process of African national AI strategies, covering authorship, adoption processes, stakeholder participation, funding and review mechanisms. Section 3 analyses the thematic priorities emerging across the 16 strategies, organised according to five cross-cutting themes. For each theme, the analysis identifies what African governments are collectively prioritising, assesses whether commitments are specific and measurable, and evaluates how strategies engage with equity and inclusion. Section 4 presents the recommendations, while Section 5 brings together the report’s broader implications and offers a conclusion.

## 1.3 Data and Methodology

This report is based on a thematic analysis of 16 national AI strategy documents across Africa covering Benin, Côte d’Ivoire, Egypt, Ethiopia, Ghana, Kenya, Lesotho, Libya, Mauritania, Mauritius, Nigeria, Rwanda, South Africa, Tanzania, Zambia and Zimbabwe (Table 2). The analysis covers both formally adopted national AI strategies and publicly available drafts that are sufficiently detailed to support the analysis. Strategy documents published in French and Arabic were translated into English using the translation tool DeepL, with key policy terms manually verified against the original text.

The analysis began with the qualitative extraction and clustering of the formal components of each strategy, including its pillars, objectives and enablers. After translation, the documents were cleaned and standardised, and common stop words were removed before Latent Dirichlet Allocation (LDA) topic modelling was applied. Alternative topic specifications were tested, and the final model was selected based on coherence and interpretability. The resulting topics were compared with the qualitative coding and word-frequency analysis of the full texts to identify recurring themes and frequently used terms. The findings from the qualitative clustering, LDA topic modelling and word-frequency analysis were then consolidated into five cross-cutting themes representing the priorities articulated across the 16 strategies.

Within each theme, we assess what African governments are collectively prioritising, whether commitments are specific and implementation-ready, how the strategies engage with equity and inclusion, and the extent to which they target Africa-specific constraints, including infrastructure challenges, economic informality, data scarcity and dependency risks. The report also examines how the strategies are formulated, including their authorship, funding, stakeholder participation and review mechanisms. This assessment draws on information contained in the strategy documents alongside government publications, policy statements and reports from civil society organisations and international bodies.

**Table 2. List of the 16 national AI strategy/policy documents analysed**

| No | Country | Strategy Title | Year | Lead/Issuing Body | Policy Status |
| --- | --- | --- | --- | --- | --- |
| 1 | Benin | National Artificial Intelligence and Big Data Strategy | 2023 | Ministry of Digital Affairs and Digitalisation | Adopted |
| 2 | Côte d'Ivoire | Stratégie Nationale de l'Intelligence Artificielle – SNIA 2030 | 2025 | Ministry of Digital Transition and Digitalisation | Adopted |
| 3 | Egypt | Egypt National Artificial Intelligence Strategy (Second Edition) 2025–2030 | 2025 | National Council for Artificial Intelligence | Adopted |
| 4 | Ethiopia | The National Artificial Intelligence Policy | 2024 | Ministry of Innovation and Technology / Ethiopian Artificial Intelligence Institute | Adopted |
| 5 | Ghana | Republic of Ghana National Artificial Intelligence Strategy 2025-2035 | 2026 | Ministry of Communication, Digital Technology and Innovations | Adopted |
| 6 | Kenya | Kenya Artificial Intelligence Strategy (2025–2030) | 2025 | Ministry of Information, Communications and the Digital Economy | Adopted |
| 7 | Lesotho | National Artificial Intelligence and Big Data Strategy | 2025 | Ministry of Information, Communications, Science, Technology and Innovation | Draft |
| 8 | Libya | للذكاء<br>الاصطناعي في دولة ليبيا<br>2030-2025<br>National Artificial Intelligence Strategy in the State of Libya 2025–2030 | 2026 | General Information Authority | Adopted |
| 9 | Mauritania | National Artificial Intelligence and Big Data Strategy | 2025 | Ministry of Digital Transformation, Innovation and Modernisation of Administration | Adopted |
| 10 | Mauritius | National Artificial Intelligence and Big Data Strategy | 2026 | Ministry of Information Technology, Communication and Innovation | Adopted |
| 11 | Nigeria | National Artificial Intelligence and Big Data Strategy | 2025 | Federal Ministry of Communications, Innovation and Digital Economy | Adopted |
| 12 | Rwanda | National Artificial Intelligence and Big Data Strategy | 2023 | Ministry of ICT and Innovation | Adopted |
| 13 | South Africa | National Artificial Intelligence and Big Data Strategy | 2024 | Department of Communications and Digital Technologies | Policy Framework |
| 14 | Tanzania | National Artificial Intelligence and Big Data Strategy | 2025 | Ministry of Communication and Information Technology | Draft |
| 15 | Zambia | National Artificial Intelligence and Big Data Strategy | 2024 | Ministry of Technology and Science | Adopted |
| 16 | Zimbabwe | National Artificial Intelligence and Big Data Strategy | 2026 | Ministry of ICT, Postal and Courier Services (MICTPCS) | Adopted |

AFRICAN OBSERVATORY ON RESPONSIBLE ARTIFICIAL INTELLIGENCE

Global Center on AI Governance

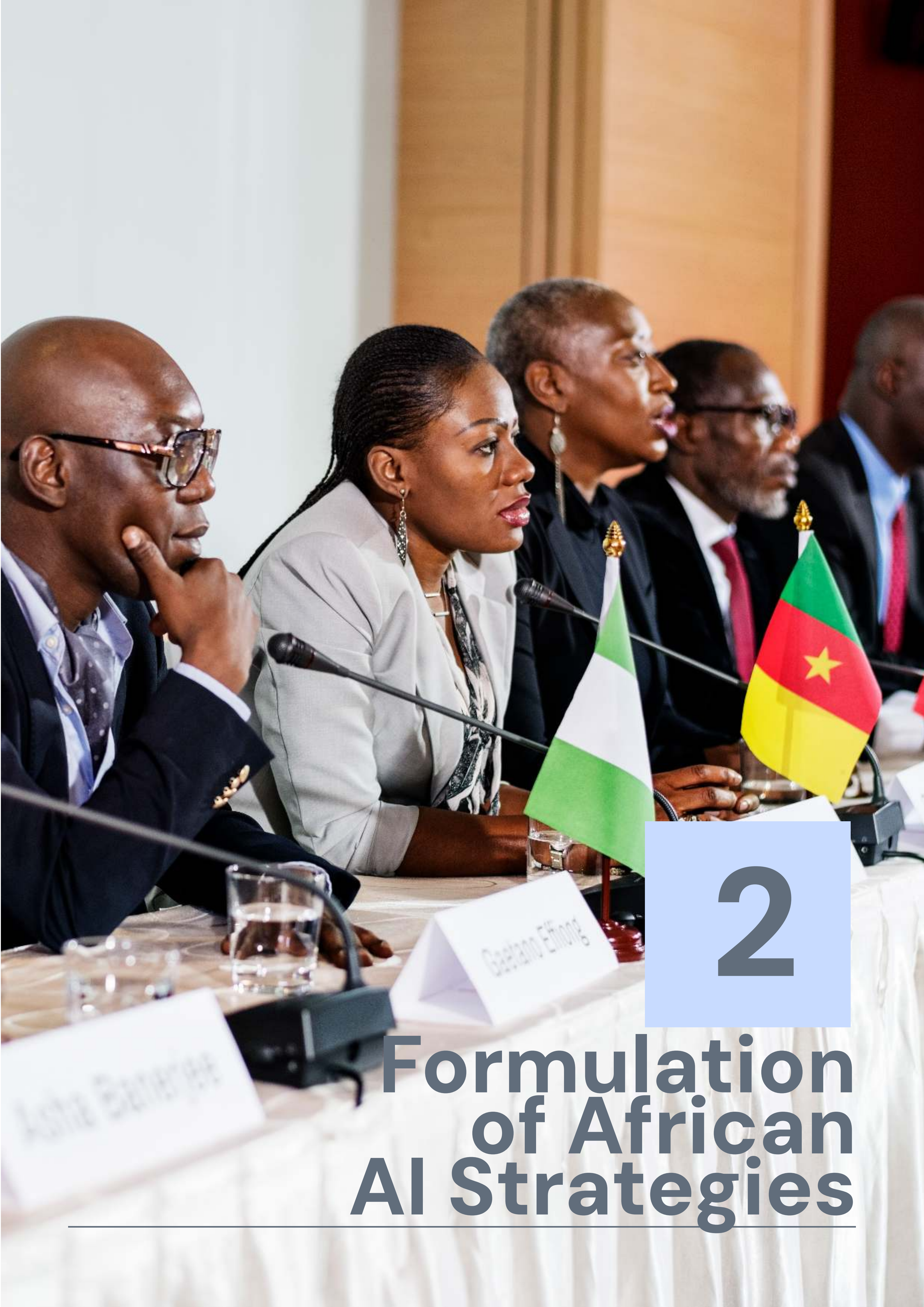

# 2 Formulation of African AI Strategies

# 2 Formulation of African AI strategies

The formulation process of a national AI strategy provides insight into the domestic ownership and institutional capacity available to deliver a country’s AI goals. For African AI strategies, this is particularly important because external authorship and funding may shape priorities, and the structure and breadth of stakeholder participation affect the inclusiveness and credibility of the final document. It also raises questions about domestic ownership and the extent to which national AI strategies reflect locally defined policy priorities.

Strategy review mechanisms also indicate whether the strategy is designed as a static policy statement or a living document that responds to policy feedback, implementation evidence or technological change. For instance, Nigeria and Kenya first published draft strategies and subsequently incorporated consultation feedback before adopting a final strategy.[12] Weak review mechanisms increase the risk of a strategy becoming a fixed planning document with limited capacity to adapt as AI systems advance and AI governance frameworks evolve. This section assesses the formulation of African AI strategies across four dimensions: authorship, stakeholder participation, funding and review mechanisms.

## 2.1 Strategy Development and Authorship

Most of the AI strategies examined involved some level of external participation in the formulation process. However, despite extensive participation by development agencies, international organisations, think tanks and private-sector actors, most strategies remained formally government-led; external actors were typically involved as funders, facilitators, advisors or technical partners rather than as primary authors.

External support helps governments deal with capacity constraints, particularly where ministries lack the technical expertise, institutional resources or comparative policy experience needed to develop a national AI strategy. It can also help align domestic strategies with emerging international norms and standards. Their contribution, however, also raises concerns about domestic ownership and the extent of external influence on a country’s strategic AI priorities.

The significance of these concerns depends on the depth of involvement of the external partners. For instance, Zambia’s strategy was formulated with the Tony Blair Institute for Global Change providing technical support in the drafting process.[13] Ghana’s strategy credits the Future Society (TFS) with leading its strategy policy analysis and separately acknowledges the German Development Cooperation’s (GIZ) FAIR Forward as a technical and financial supporter.[14] Rwanda’s National AI Policy also mentions GIZ FAIR Forward and TFS jointly as supporting partners in its strategy formulation alongside MINICT, RURA and the Rwanda Centre for the Fourth Industrial Revolution.[15] In these countries, external partners were embedded in the formulation process over an extended period, shaping the strategy’s analytical and technical foundations or co-developing alongside government ministries.

[12] Nigeria published its draft strategy in August 2024 and a final version in September 2025. After adopting its AI Strategy in March 2025 following several consultations, Kenya is in a new consultation process for its draft ‘Artificial Intelligence and Other Emerging Technologies Policy 2026’.

[13] Ministry of Technology and Science, Republic of Zambia, National Artificial Intelligence Strategy 2024–2026 (2024), 9, https://www.mots.gov.zm/wp-content/uploads/2025/02/Zambia-Ai-Strategy-Book-option-2.pdf

In several other strategies, external contributions were limited to financial and advisory support, or methodological tools, without sustained involvement in the strategy’s drafting. Nigeria’s four-day co-creation workshop in April 2024 was convened by the Federal Ministry of Communications, Innovation and Digital Economy, with support from the United Nations Development Programme (UNDP), the United Nations Educational, Scientific and Cultural Organization (UNESCO), Luminate, Meta, and Google, among others.[16]

Zimbabwe’s strategy was drafted with support from UNESCO and experts from its network of AI Ethics Experts without Borders, working closely with Zimbabwe’s Ministry of Information, Communication Technology and Postal and Courier Services.[17] Kenya’s National AI Strategy was also led by the Ministry of Information, Communications and the Digital Economy, supported by a national task force and a Technical Working Group, with additional support from international partners including the European Union, GIZ and the UNDP.[18]

The remaining strategies were formulated through predominantly government-led processes. In several cases, the publicly available strategy documents and accompanying official materials did not identify an external development partner as participating in their formulation. Benin’s strategy was developed in two phases by the Ministry of Digital Affairs and Digitalisation, drawing on government sectoral departments, the private sector, and academic organisations, with no external partner named in the formulation process.[19]

---

[14] Ministry of Communications, Digital Technology and Innovations, Republic of Ghana, National Artificial Intelligence Strategy 2025–2035 (2025), 16, https://www.africadataprotection.org/Ghana-AI-Strat.pdf

[15] Ministry of ICT and Innovation, Republic of Rwanda, The National AI Policy (2023), 1, https://www.ictworks.org/wp-content/uploads/2023/12/Rwanda_Artificial_Intelligence_Policy.pdf

[16] Federal Ministry of Communication, Innovation and Digital Economy, Federal Republic of Nigeria, National Artificial Intelligence Strategy (2025), 9, 76–80, https://ncair.nitda.gov.ng/wp-content/uploads/2025/09/National-Artificial-Intelligence-Strategy-19092025.pdf

[17] Ministry of ICT and Postal and Courier Services, Government of Zimbabwe, ‘Acknowledgments’, in Zimbabwe National Artificial Intelligence (AI) Strategy 2026–2030 (2026), https://veritaszim.net/sites/veritas_d/files/Zimbabwe%20National%20Artificial%20Intelligence%20Strategy.pdf

[18] Ministry of Information, Communications and the Digital Economy, Republic of Kenya, Kenya Artificial Intelligence Strategy 2025–2030 (2025), 12, https://ict.go.ke/sites/default/files/2025-03/Kenya%20AI%20Strategy%202025%20-%202030.pdf

[19] Ministry of Digital Affairs and Digitalisation, Republic of Benin, National Artificial Intelligence and Big Data Strategy 2023–2027 (2023), 11, https://numerique.gouv.bj/assets/documents/national-artificial-intelligence-and-big-data-strategy-1682673348.pdf

South Africa’s draft policy was also developed domestically by the Department of Communications and Digital Technologies, drawing on 32 submissions received on an earlier 2024 Policy Framework.[20] Mauritius’s 2018 strategy was developed over seven sessions by a nine-member Working Group on AI, chaired by a senior adviser in the Prime Minister’s Office and reporting to a steering committee chaired by the Secretary to the Cabinet. The Economic Development Board acted as secretariat and drafted the report.[21] Its revised 2026 strategy was, however, developed with the UNDP playing a central role, using its AI Strategy methodology to guide multi-stakeholder consultations.[22]

## 2.2 Stakeholder Participation

Stakeholder participation in the AI strategies reviewed generally centred on actors with existing institutional access and provided less evidence of direct participation by communities most likely to be impacted by AI deployment. The strategies varied significantly in the level of detail they provide on who participated, how participation was organised, and how feedback was incorporated into the final strategy. Kenya provides a good example of extensive stakeholder participation: participants across 17 counties were engaged through key informant interviews, focus group discussions, expert consultations, town halls held at county innovation hubs, and an online survey. A multi-stakeholder working group guided the drafting process through iterative consultations, and a public draft was released for validation before the strategy’s launch in March 2025.[23]

Ghana, Zimbabwe and Nigeria also provide relatively detailed evidence of consultation processes. Ghana’s strategy emerged from a four-year process involving expert interviews, public-sector workshops and a consultation process that included targeted engagement with specialist organisations representing women and underrepresented groups, including Developers in Vogue and WiMLDS Accra, rather than solely through general consultation channel.[24]Zimbabwe’s strategy records consultations across four geographic locations and diverse institutions from government, academia, industry, civil society and regional and international organisations, including the Women’s University in Africa, vocational and teacher-training colleges outside the capital city, the Zimbabwe Council of Churches, the Chamber of Mines Zimbabwe, and the Computer Society of Zimbabwe.[25] Nigeria’s strategy development process combined a national co-creation workshop involving more than 120 stakeholders from government, industry, academia and research, start-ups, civil society and the Nigerian diaspora, with a public consultation period and subsequent rounds of public feedback.[26] These countries provide the clearest evidence of efforts to engage stakeholders beyond core government institutions.

---

[20]Department of Communications and Digital Technologies, South Africa, SA National AI Policy Framework (2024), https://www.dcdt.gov.za/sa-national-ai-policy-framework/file/338-sa-national-ai-policy-framework.html; Department of Communications and Digital Technologies, South Africa, ‘Draft South Africa National Artificial Intelligence (AI) Policy’, Government Gazette no. 54477, Notice 3880 of 2026 (10 April 2026), 2, https://www.gov.za/sites/default/files/gcis_document/202604/54477gen3880.pdf

[21]Working Group on Artificial Intelligence, Government of Mauritius, Mauritius Artificial Intelligence Strategy (2018), 1

[22]Ministry of Information Technology, Communication and Innovation, Government of Mauritius, AI for Mauritius (AIM) (2026), 20, https://aim.govmu.org/aim/ai-strategy/; UNDP, ‘Mauritius Launches National AI Strategy and FAIR Guidelines Supported by UNDP’ (2026) https://www.undp.org/mauritius-seychelles/press-releases/mauritius-launches-national-ai-strategy-and-fair-guidelines-supported-undp

[23]Ministry of Information, Communications and the Digital Economy, Kenya, Kenya Artificial Intelligence Strategy, 22–23, 45–48; David Indeje, ‘Kenya’s Path to AI: Launch of Kenya’s National AI Strategy Development Process’, KICTANet (8 April 2024) https://www.kictanet.or.ke/kenyas-path-to-ai-launch-of-kenyas-national-ai-strategy-development-process/

[24]Ministry of Communications, Digital Technology and Innovations, Ghana, National Artificial Intelligence Strategy, 11–12, 16; The Future Society, ‘Stakeholder Consultation Workshops Drive Insights for National AI Strategies in Tunisia and Ghana’ (9 June 2022) https://thefuturesociety.org/stakeholder-consultation-workshops-drive-insights-for-national-ai-strategies-in-tunisia-and-ghana/

Several other countries document consultation processes but provide less information on participant composition or the role of public engagement in shaping the final strategy. For example, Rwanda engaged more than 120 participants through workshops and stakeholder surveys. However, the consultation identified participants only by broad institutional categories, such as the public and private sectors, academia and civil society.[27] Benin also mentions government representatives and other key stakeholders participating in developing and validating its AI strategy, but it provides no participant numbers, detailed composition, consultation methods, or account of how stakeholder input shaped the final document.[28] Côte d’Ivoire reports more than 1,500 contributors, including participants from public administration, the private sector, academia, civil society and technical and financial partners. Although the strategy states that contributors came from all regions, it provides limited information on the composition and regional breakdown of the contributors, how the reported figure was calculated, or how their input influenced the final document.[29] In these cases, broad consultation is present in the strategy formulation, but the depth and breadth of participation are more difficult to assess.

At the other end of the spectrum, some strategies provide little evidence of broad public participation. Ethiopia’s National AI Policy identifies the Ethiopian Artificial Intelligence Institute as leading its development but does not provide any detail on consultation methods, participant composition or opportunities for open public input.[30] Opportunities for participation and public engagement varied substantially between countries and most figures were self-reported rather than independently verified, so larger participation numbers are not necessarily proof of more inclusive consultation processes. The omission of specific groups might also not imply a complete lack of engagement. These approaches reflect the considerable variation in the degree of transparency, scope and documentation of participation across the strategies reviewed.

---

[25] Ministry of ICT and Postal and Courier Services, Government of Zimbabwe, Zimbabwe National Artificial Intelligence (AI) Strategy, 57–58

[26] Federal Ministry of Communication, Innovation and Digital Economy, Nigeria, National Artificial Intelligence Strategy, 10, 58, 60

[27] Ministry of ICT and Innovation, Rwanda, The National AI Policy, 6

[28] Ministry of Digital Affairs and Digitalization, Benin, National Artificial Intelligence and Big Data Strategy, 3, 42

[29] Ministère de la Transition Numérique et de la Digitalisation, République de Côte d’Ivoire, Stratégie Nationale de l’Intelligence Artificielle à l’Horizon 2030 (2024), 3–4, https://telecom.gouv.ci/new/uploads/publications/174196670372.pdf

[30] Ministry of Innovation and Technology, Federal Democratic Republic of Ethiopia, National Artificial Intelligence Policy (2024), 58, https://www.lawethiopia.com/images/Policy_documents/Ethiopian%20ai%20policy.pdf

## 2.3 Funding Mechanisms

Funding plays a significant role in AI strategy formulation because it does more than enable meetings, consultations and technical assistance. It can also shape the methodological frameworks through which strategy priorities are organised. Funding information across the AI strategies is unevenly documented, and most strategy documents do not disclose how the formulation process itself was financed. Where funding is documented, external funders play a prominent role. Foreign bilateral donors, multilateral institutions and development organisations frequently appear in the strategy development process, and African development finance institutions are rarely identified in the funding lands cape. Kenya’s strategy development process was financed by the European Union and Germany’s Federal Ministry for Economic Cooperation and Development, with GIZ serving as the implementing organisation.[31]

Ghana’s strategy received financial assistance from GIZ FAIR Forward, the Smart Africa Alliance, and the Foreign, Commonwealth and Development Office of the United Kingdom through the British High Commission.[32] Nigeria’s AI strategy development process received philanthropic funding from Luminate, which committed USD 1.5 million over three years to the AI Collective, an implementation body established to support the ongoing development of the strategy and managed by Data Science Nigeria, Lagos Business School, and the Centre for Journalism Innovation and Development.[33] Zimbabwe’s strategy had financial support from both domestic and international sources. The Ministry of ICT, Postal and Courier Services and the Postal and Telecommunications Regulatory Authority of Zimbabwe provided domestic financial support, with the United Nations in Zimbabwe providing additional technical and financial support throughout the process. [34]Several countries did not document external financial support for the formulation of their AI strategies, including Benin, Egypt, South Africa and Tanzania.

This concentration of documented external strategy development funding in a small number of countries mirrors a broader pattern in AI investment on the continent. Research on AI infrastructure financing in Africa has found that investment is disproportionately concentrated in a few

---

[31] Ministry of Information, Communications and the Digital Economy, Kenya, Kenya Artificial Intelligence Strategy, 89

[32] Ministry of Communication, Digital Technology and Innovations, Ghana, National Artificial Intelligence Strategy 2025–2035, 16

[33] Luminate, Partnerships Will Ensure Inclusivity for Nigeria’s AI Strategy (2 May 2024) https://luminategroup.com/posts/news/partnerships-nigeria-ai-strategy/en

[34] Ministry of ICT and Postal and Courier Services, Government of Zimbabwe, ‘Acknowledgments’

.

countries, with Egypt, Kenya, Nigeria and South Africa attracting the bulk of the capital.[35] The implication for strategy development is that the countries most likely to receive external support for formulating AI strategies are also those that already attract the most AI investment, while countries with fewer existing resources are left to develop strategies with limited external support.

## 2.4 Policy Review and Revision Mechanisms

Evaluation and review mechanisms enable governments to shift their policy priorities or commitments based on evidence from public input or implementation. Several of the AI strategies analysed incorporate mechanisms for monitoring, evaluation or tracking implementation, but often omit specific details on how the resulting evidence would lead to changes within the AI strategy. Some strategies incorporated formulation mechanisms to shape the strategy’s content before its official launch. For example, Kenya published a draft strategy in January 2025 for public validation before the final strategy was launched in March 2025.[36]

Nigeria also published its draft strategy for open public comment in August 2024, after a co-creation workshop in April 2024, with public feedback and expert review continuing through January 2025 before the strategy was revised and finalised.[37] In both cases, the feedback received was incorporated into the strategies before they were officially launched.

South Africa’s Department of Communications and Digital Technologies also published a ‘National AI Policy Framework’ in 2024 for public input, and received 32 submissions from industry, civil society and the public.[38] Those submissions informed the 2026 draft policy, which was published in April 2026 for a 60-day statutory public comment period,[39] but was soon withdrawn after journalists found several non-existent citations within the document.[40] Government officials have indicated that a revised version was expected to be submitted to Cabinet by November 2026 and released for public comment by January 2027.[41]

Some countries have revised their AI

---

[35] Kai-Hsin Hung, Sumaya N. Adan, Krupa Suchak, Armita S. Barzoki, Kofi Yeboah, and Mohammad A. Anwar, ‘Financing Artificial Intelligence Infrastructure: Mapping AI Infrastructure Investment and Compute Governance across Africa’ (2026) Computers and Society 1–2, https://doi.org/10.48550/arXiv.2606.28404

[36] Ministry of Information, Communications and the Digital Economy, Republic of Kenya, Kenya National Artificial Intelligence Strategy 2025–2030: Draft for Public Validation (14 January 2025) https://tinyurl.com/4jsw6nsz

[37] Federal Ministry of Communications, Innovation and Digital Economy, Nigeria, ‘Ministry’s Artificial Intelligence Strategy Workshop to Attract 120 Experts from across the World’ (13 April 2024) https://fmcide.gov.ng/ministrys-artificial-intelligence-strategy-workshop-to-attract-120-experts-from-across-the-world/

[38] Department of Communications and Digital Technologies, South Africa, SA National AI Policy Framework

[39] Department of Communications and Digital Technologies, South Africa, ‘Draft South Africa National Artificial Intelligence (AI) Policy’

[40] Nellie Peyton and Alison Williams, ‘South Africa Withdraws AI Policy Due to Fake AI-Generated Sources’ Reuters (27 April 2026) https://www.reuters.com/world/africa/south-africa-withdraws-ai-policy-due-fake-ai-generated-sources-2026-04-27/

[41] Nqobile Dludla, ‘South Africa Targets January 2027 for Revised AI Policy after Earlier Withdrawal’ Reuters (26 May 2026), https://www.reuters.com/world/africa/south-africa-targets-january-2027-revised-ai-policy-after-earlier-withdrawal-2026-05-26/

governance frameworks after initial adoption. Egypt published its first national AI strategy in 2020, followed by an OECD external review in 2024 and a revised second edition published for 2025–2030.[42] The second edition builds on the earlier strategy, giving greater attention to domestic AI industry and foundational models, and incorporates the Egyptian Charter for Responsible AI, shifting the emphasis from technology adoption to sovereign AI development and integrating the Egyptian Charter for Responsible AI.[43] Mauritius published its first AI strategy in 2018, written by the Economic Development Board. In April 2026, the government launched a revised National AI Strategy alongside new FAIR Guidelines, developed through multi-stakeholder consultations facilitated by the UNDP using its AI Strategy methodology. The revised strategy positions Mauritius as a regional AI leader for the Small Island Developing States and incorporates ethical and governance frameworks absent from the 2018 version.[44]

Benin provides an institutional model for implementation adjustments rather than a formal revision of its strategy document. Its National Artificial Intelligence and Big Data Strategy prescribes annual evaluation, within an evaluation framework under Decree no. 2021–586 providing for corrective action and the adjustment of the scope of work packages for the subsequent implementation phases based on evaluation findings.[45] The decree requires regular evaluation and adjustments to implementation plans within the broader public-investment framework.[46] Ethiopia also requires policy outcomes to be evaluated every three years and the policy may be amended when necessary, but it does not prescribe an amendment procedure.[47]

Other strategies provide varying degrees of specificity on future review and revision, ranging from fixed revision cycles to broadly defined monitoring and adaptation functions. Côte d’Ivoire specifies a formal five-year revision cycle, with major amendments requiring government approval before their official incorporation.[48] Rwanda recommends a Responsible AI Office to lead implementation and monitoring,[49] which has now been replaced by the National Artificial Intelligence Agency (NAIA), an institution with broader mandates on supporting government’s AI ambition across research and development (R&D), skills development, ethics and governance, and international engagements.[50] Ghana also proposed a Responsible AI Authority to oversee monitoring and evaluation and use the findings to adapt policy, but the strategy does not establish a timetable or procedure for issuing a formally revised strategy.[51] Tanzania’s draft framework provides a comparatively detailed adaptation mechanism. It proposes revised action plans or policy adjustments based on evidence and evaluation findings, and an adaptation and revision report that documents the rationale for change, proposed revisions, resource implications and updated implementation plans. Its Monitoring, Evaluation, Learning and Adaptation framework is also intended to track implementation progress and ensure that the strategy remains responsive and flexible by adjusting priorities and interventions in line with technological developments, stakeholder feedback and emerging national needs.[52]

---

[42] National Council for Artificial Intelligence, Republic of Egypt, Egypt National Artificial Intelligence Strategy (2021) 5, 70–72, https://mcit.gov.eg/Upcont/Documents/Publications_672021000_Egypt-National-AI-Strategy-English.pdf

[43] National Council for Artificial Intelligence, Republic of Egypt, Egypt National Artificial Intelligence Strategy: Second Edition 2025–2030 (2025) https://ai.gov.eg/SynchedFiles/en/Resources/AIstrategy%20English%2016-1-2025-1.pdf

[44] UNDP, ‘Mauritius Launches National AI Strategy and FAIR Guidelines Supported by UNDP’ (10 April 2026) https://www.undp.org/mauritius-seychelles/press-releases/mauritius-launches-national-ai-strategy-and-fair-guidelines-supported-undp

[45] Ministry of Digital Affairs and Digitalisation, Benin, National Artificial Intelligence and Big Data Strategy, 44

[46] Présidence de la République, République du Bénin, Décret no. 2021–586 du 10 novembre 2021 fixant le cadre général de gestion des investissements publics (10 November 2021) arts. 26 and 28, 10, https://budgetbenin.bj/wp-content/uploads/2023/03/Decret-2021-586-Investissements.pdf

[47] Ministry of Innovation and Technology, Ethiopia, National Artificial Intelligence Policy, 64–65

[48] Ministère de la Transition Numérique et de la Digitalisation, République de Côte d’Ivoire, Stratégie nationale de l’intelligence artificielle: SNIA 2030 (2025) 60–62

[49] Ministry of ICT and Innovation, Rwanda, The National AI Policy, 6

Several countries, including Angola, Ethiopia, Ghana, Kenya, Morocco and Nigeria, are moving towards legislative frameworks that could give their AI governance commitments a more durable institutional basis. Ghana’s government has developed an Emerging Technologies Bill intended to provide legal backing for AI and other frontier technologies.[53] Nigeria’s House of Representatives has introduced the Nigerian Artificial Intelligence Bill, 2025.[54] Morocco’s proposed Digital Services Framework (Digital X.0 Framework), which is in its draft stage, is positioned as a single comprehensive instrument to regulate AI, data and digital ID systems.[55] Angola published its draft AI law for public consultation in September 2025.[56]

Ethiopia’s Artificial Intelligence Institute was reported in April 2026 to be finalising the draft AI Development and Regulation Proclamation 2025.[57] Kenya’s Artificial Intelligence Bill of 2026 has been introduced in parliament to establish a statutory framework for AI governance and an Office

[50] Charles Nywandwi, ‘Inside the Newly Approved National AI Agency’, The New Times (23 June 2026) https://www.newtimes.co.rw/article/36769/news/inside-the-newly-approved-national-ai-agency/amp

[51] Ministry of Communication, Digital Technology and Innovations, Ghana, National Artificial Intelligence Strategy, 34

[52] Ministry of Communication and Information Technology, United Republic of Tanzania, The Tanzania National Artificial Intelligence Strategy Framework – Draft (2025) 42–44, https://www.mawasiliano.go.tz/uploads/documents/sw-1753973562-Final%20Tanzania%20NAI%20Strategic%20Framework%20rev2%20wTC%20-%20AN%20Commented%20-%2031%20July%202025%20(4).pdf

[53] Ghana Business Regulatory Reforms Portal, ‘Public Consultation on: Emerging Technologies Bill, 2025’ (2025) https://www.brr.gov.gh/consultation?cd=NDU=. The bill itself can be accessed here: https://www.brr.gov.gh/acc/consultation/docs/MoCDTI-EMERGING-TECHNOLOGIES-DRAFT-BILL-2025-2%20(1).pdf

[54] National Assembly of the Federal Republic of Nigeria, ‘A Bill for an Act to Provide for the Governance, Regulation, Development, And Ethical Use of Artificial Intelligence Systems In Nigeria and for Related Matters’ https://ir.nilds.gov.ng/bitstream/handle/123456789/3447/A%20BILL%20FOR%20AN%20ACT%20TO%20PROVIDE%20FOR%20THE%20GOVERNANCE%2C%20REGULATION%2C.pdf?sequence=1&isAllowed=y

[55] Samira Njoya, ‘Morocco Drafts Landmark Law to Govern AI, Data, and Digital Identity’, We Are Tech Africa (4 November 2025) https://www.wearetech.africa/en/fils-uk/news/tech/morocco-drafts-landmark-law-to-govern-ai-data-and-digital-identity

[56] Ministry of Telecommunications, Information and Communication Technologies, Republic of Angola, Draft Law on Artificial Intelligence (September 2025) https://consultapublica.minttics.gov.ao/storage/docs/Proposta%20de%20Lei%20Sobre%20a%20Intelig%C3%AAncia%20Artificial.pdf

[57] Kinfe Yilma and Kebene Wodajo, ‘Strategy as Governance: The Governance of AI in Africa’ (2026) 53 (2) Science and Public Policy 236, 238, https://doi.org/10.1093/scipol/scag011

of the Artificial Intelligence Commissioner.[58]

If enacted, these legislative instruments would move AI governance commitments into binding law. This changes the revision pathway in these countries, because while strategies can be amended through administrative processes, statutory obligations require applicable legal and parliamentary processes to implement changes. Instead of a legislative bill, Mauritius designed its FAIR Guidelines to evolve into regulations as the ecosystem matures, although the maturity threshold is not defined in the strategy.[59]

[58] Senate, Parliament of Kenya, The Artificial Intelligence Bill, 2026: Bill Digest, Senate Bills no. 4 of 2026 (19 February 2026), 1–2, https://www.parliament.go.ke/sites/default/files/2026-04/Bill%20Digest%20-%20The%20Artificial%20Intelligence%20Bill%2C%20No.4%20of%202026.pdf

[59] Prime Minister’s Office, Republic of Mauritius, ‘Highlights of Cabinet Meeting – Friday 13 February 2026’ (13 February 2026), 2, https://pmo.govmu.org/CabinetDecision/2026/Highlights%20of%20Cabinet%20Meeting%20%20Friday%20%2013%20February%202026.pdf

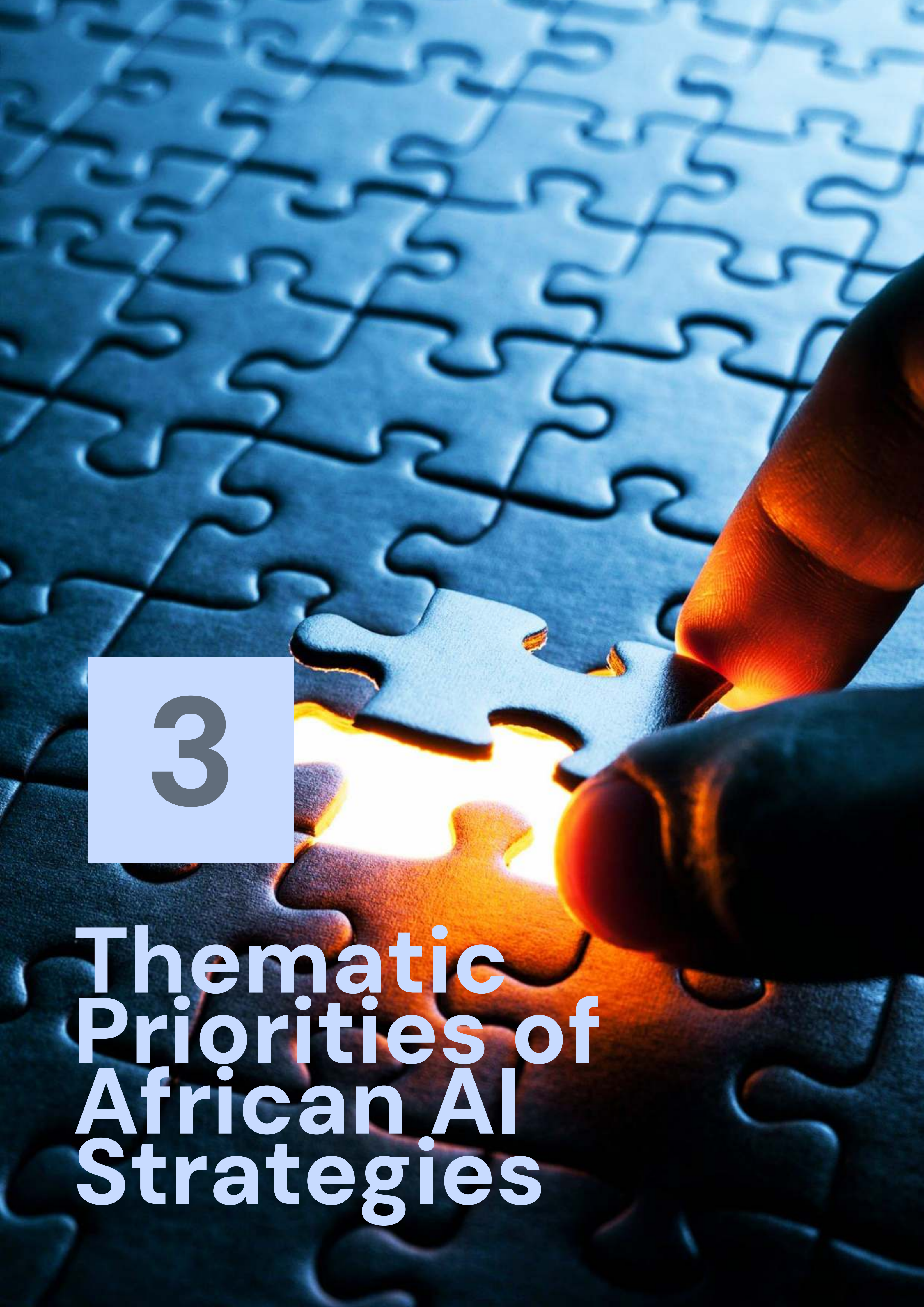

# 3

# Thematic Priorities of African AI Strategies

Despite the appearance of a fragmented AI policy landscape, our analysis of 16 national AI strategies across the continent reveals that the underlying policy trends and dynamics are more integrated than they may appear. The strategies converge around five dominant thematic priorities: data and digital infrastructure; research and innovation; economic development; governance and ethics; and human capital and education. The differences lie primarily in implementation readiness, depth and specificity of commitments.

To determine which priorities are most prominent in the strategies, we applied LDA topic-modelling analysis to the full texts of the 16 strategies to identify groups of words that frequently occur together across the documents and infer recurring underlying topics from the pattern. The resulting topics indicated repeated emphasis on areas such as infrastructure and data, research and innovation, skills and education, economic and sectoral development, and governance and regulation. These computationally identified topics broadly corresponded with the findings of our qualitative review of the core structural components of the strategies.

For the qualitative review, we extracted and clustered the formally stated pillars, objectives, priority areas and enablers within each strategy. These produced nine recurring structural clusters ranging from human capital, education and talent to data strategy and management. The framing of core structural elements varied across the strategies. Nigeria, for instance, distributes its agenda across five strategic pillars, including building foundational AI infrastructure, sustaining a world-class AI ecosystem, accelerating AI adoption and sector transformation, and developing a robust AI governance framework. Zambia, in turn, organises its strategy in relation to six pillars spanning international collaboration, policy and regulation, human capital development, infrastructure, research and innovation, and industry development.[60]

Table 3 identifies the countries whose strategies explicitly include each cluster.

[60] Federal Ministry of Communications, Innovation and Digital Economy, Nigeria, National Artificial Intelligence Strategy, 31; Ministry of Technology and Science, Zambia, National Artificial Intelligence Strategy, 33–35

**Table 3: Structural Clusters in the 16 National AI Policy Documents**

| Theme | Countries Explicitly Including The Cluster |
| --- | --- |
| Governance & Regulation | Benin, Côte d'Ivoire, Egypt, Ghana, Kenya, Lesotho, Libya, Mauritania, Nigeria, South Africa, Tanzania, Zambia, Zimbabwe |
| Ethics, Inclusion & Responsible AI | Côte d'Ivoire, Ethiopia, Ghana, Kenya, Libya, Mauritania, Mauritius, Nigeria, Rwanda, South Africa, Tanzania |
| Infrastructure & Digital Capacity | Benin, Egypt, Ethiopia, Kenya, Lesotho, Libya, Mauritania, Nigeria, Rwanda, Tanzania, Zambia, Zimbabwe |
| Human Capital, Education & Talent | Benin, Egypt, Ethiopia, Ghana, Kenya, Lesotho, Libya, Mauritania, Mauritius, Rwanda, South Africa, Tanzania, Zambia, Zimbabwe |
| Research, Innovation & Entrepreneurship | Benin, Ethiopia, Ghana, Kenya, Libya, Mauritania, Tanzania, Zambia |
| Data Strategy & Management | Egypt, Ethiopia, Kenya, Rwanda |
| International Cooperation & Partnerships | Egypt, Ethiopia, Libya, Mauritania, Mauritius, South Africa, Tanzania, Zambia |
| AI Adoption & Sector Transformation | Benin, Egypt, Ghana, Lesotho, Mauritius, Nigeria, Rwanda, South Africa, Tanzania, Zambia, Zimbabwe |
| Ecosystem, Investment & Incentives | Benin, Côte d'Ivoire, Egypt, Ethiopia, Ghana, Kenya, Mauritius, Nigeria |

AFRICAN OBSERVATORY ON RESPONSIBLE ARTIFICIAL INTELLIGENCE

Global Center on AI Governance

Following the qualitative review, the word-frequency analysis of the full texts extracts 30 most frequently occurring words in the strategies, which capture the dominant substantive policy language across the strategies. Of these 30 words, nine are classified as generic process or policy terms, including ‘global’, ‘international’, ‘project’, ‘implementation’, ‘strategic’, ‘management’, ‘local’, ‘stakeholder’ and ‘solution’, because they recur regardless of subject matter and were set aside and not assigned to a theme. The remaining 21 most frequent words, alongside the nine structural clusters earlier identified through the qualitative review, were consolidated into five cross-cutting thematic priorities: data and digital infrastructure, economic development, research and innovation, governance and ethics, and human capital and education (see Table 4 and Figure 2).

**Figure 2: Dominant Themes in African AI Strategies**

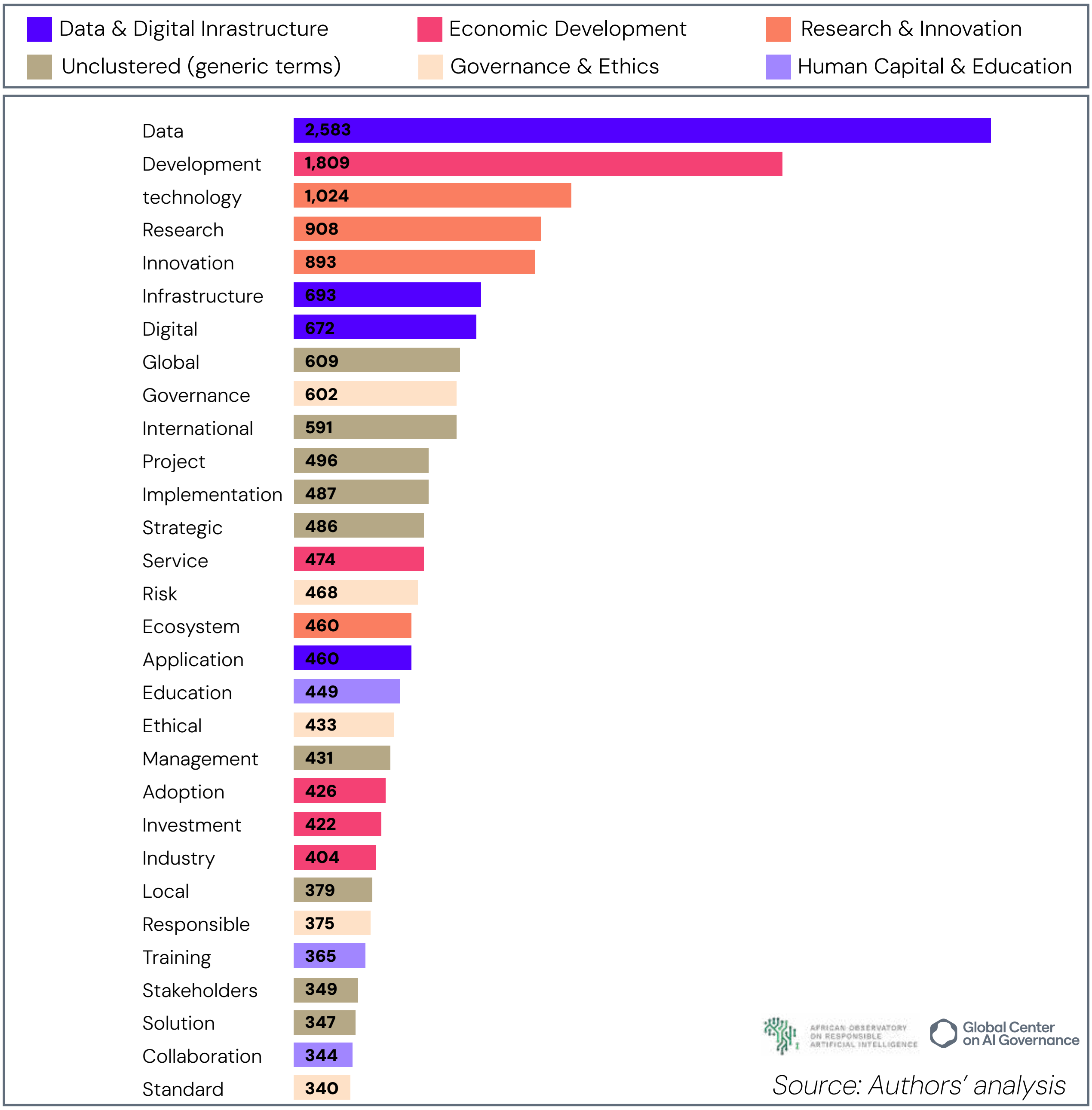

*Source: Authors’ analysis*

**Table 4: Thematic Priorities in African National AI Strategies Based on Analysis Above.**

| Key Theme | Supporting Keywords | Total Occurrence |
| --- | --- | --- |
| Data & Digital Infrastructure | data, infrastructure, digital, application | 4,408 |
| Economic Development | development, investment, industry, adoption, service | 3,535 |
| Research & Innovation | technology, research, innovation, ecosystem | 3,285 |
| Governance & Ethics | governance, ethical, responsible, risk, standard | 2,218 |
| Human Capital & Education | education, training, collaboration | 1,158 |

AFRICAN OBSERVATORY ON RESPONSIBLE ARTIFICIAL INTELLIGENCE

Global Center on AI Governance

The sections below examine each of these themes in turn, assessing what African governments are collectively prioritising, how well those priorities translate into credible commitments, how strategies engage with issues of equity and inclusion, and the extent to which the strategies consider Africa-specific challenges, including infrastructure constraints, economic informality, data scarcity and dependency risks.

## 3.1 Data and Digital Infrastructure

Data emerged as the dominant policy priority across all 16 national AI strategies analysed in this report, frequently discussed alongside and viewed as mutually reinforcing to infrastructure. This emphasis reflects the structural realities under which African AI policy is being developed. While about 18% of the world’s population live in Africa, the continent hosts less than 1% of global data centre capacity.[61] Access to AI computing infrastructure is even more geographically concentrated; a study on the physical infrastructure offerings of nine major cloud providers found that South Africa was the only African country hosting public cloud infrastructure supporting AI training or inference.[62] For African governments, this creates an urgent need for data and digital infrastructure that can support AI systems as they advance.

Different countries place greater emphasis on distinct dimensions of data policy for AI. Mauritius, for example, frames data governance largely through cybersecurity, privacy, data protection and institutional safeguards.[63] Kenya focuses on data sovereignty and the development of representative local datasets for context-specific AI systems.[64] Benin and Ethiopia prioritise standardised systems for data collection, sharing, management and accessibility.[65] This variation in perspectives shows that, while African governments broadly agree that data is foundational to AI development, the strategies do not adopt a single common model of AI data governance.

### *3.1.1 Data Governance Architecture*

Mentions of digital infrastructure occurred alongside some of the most ambitious commitments in the AI strategies. The more developed implementation plans for infrastructure commitments come from countries that consider data governance, compute capacity and institutional oversight together. Egypt, for example, has a dedicated Data Centre Regulatory Framework, and its AI strategy proposes a comprehensive data governance framework to improve data lifecycle management.[66] Côte d’Ivoire, Kenya, Benin and Ethiopia also place AI infrastructure development alongside data governance and institutional measures, although they propose different institutional models. Côte d’Ivoire combines plans for national data centres, advanced

---

[61] African Actors of Data Center Association, ‘The Economic Report: Data Centres in Africa’ (2026), 6, https://africadca.org/en/data-centres-in-africa-2026-the-economic-report

[62] Public cloud here refers to on-demand cloud services where a third-party provider (mostly hyperscalers) owns and manages servers, storage and hardware in a data centre and offers services to multiple clients. It does not refer to cloud services owned by the government or public sector. Zoe J. Hawkins, Vili Lehdonvirta and Boxi Wu, ‘AI Compute Sovereignty: Infrastructure Control across Territories, Cloud Providers, and Accelerators’, Working paper (2025), SSRN, 7–9, https://doi.org/10.2139/ssrn.5312977

[63] Ministry of Information Technology, Communication and Innovation, Mauritius, AI for Mauritius (AIM), 50–53

[64] Ministry of Information, Communications and the Digital Economy, Kenya, Kenya Artificial Intelligence Strategy, 66–70

[65] Ministry of Innovation and Technology, Ethiopia, National Artificial Intelligence Policy, 43–45; Ministry of Digital Affairs and Digitalisation, Benin, National Artificial Intelligence and Big Data Strategy, 22, 24

[66] OECD, Artificial Intelligence Review of Egypt (2024) 36, https://www.oecd.org/content/dam/oecd/en/publications/reports/2024/05/oecd-artificial-intelligence-review-of-egypt_3c437131/2a282726-en.pdf; National Council for Artificial Intelligence, Egypt, Egypt National Artificial Intelligence Strategy: Second Edition, 55–56

computing infrastructure and secure data-sharing platforms with the the establishment of a specialised authority to oversee the collection, processing and use of data in AI projects.[67] Kenya discusses AI infrastructure and data as distinct but closely related issues. Alongside investments in connectivity, cloud services and computing capacity, the Kenya strategy proposes a national data-governance framework to improve data quality, accessibility and sharing while managing privacy, security and data sovereignty.[68] Unlike Côte d’Ivoire, however, it does not set out a specific institutional body responsible for implementing this framework.

Benin and Ethiopia provide more structured examples of data-governance architecture. Benin proposes a mass data management model covering organisational arrangements, governance and technical tools. It also assigns responsibility for public-sector data to chief data officers within public administrations to oversee data collection and management, and a phased data-processing chain built in line with the National Interoperability Platform for data cleaning and integration.[69] Ethiopia’s policy also calls for a legal framework governing data development, use and management. It proposes a national data-collection system, AI databases in public and private institutions, a public data-sourcing platform, national data-quality measurement, and systems for fair access and research-specific data sharing.[70] Libya and Lesotho also translate infrastructure and data priorities into more concrete implementation arrangements by identifying responsible institutions and implementation timelines.[71]

Some other strategies recognise the relationship between AI infrastructure, data governance and implementation capacity but had less clarity as regards operationalising this recognition into deliverable implementation plans. For instance, Mauritania proposes shared data infrastructure, a public data space and sector-specific cloud platforms, but it provides limited detail on institutional responsibility.[72] South Africa’s National Artificial Intelligence Policy Framework also identifies supercomputing capacity and standardised data-governance practices as priorities but does not assign responsible institutions or measurable delivery targets.[73]

---

[67] Ministère de la Transition Numérique et de la Digitalisation, Côte d’Ivoire, Stratégie nationale de l’intelligence artificielle:SNIA 2030, 20, 25, 32

[68] Ministry of Information, Communications and the Digital Economy, Kenya, Kenya Artificial Intelligence Strategy 2025–2030, 64–71

[69] Ministry of Digital Affairs and Digitalisation, Benin, National Artificial Intelligence and Big Data Strategy, 22, 36–37

[70] Ministry of Innovation and Technology, Ethiopia, National Artificial Intelligence Policy, 43–44

[71] General Information Authority, Libya, National Artificial Intelligence Strategy in the State of Libya 2025–2030 (2025), 14–16, https://www.gia.gov.ly/wp-content/uploads/2026/02/Ai-Strategy_Libya-IOT-Report1.pdf ; Ministry of Information, Communications, Science, Technology and Innovation, Kingdom of Lesotho, Artificial Intelligence Policy and Implementation Plan, Second Draft (2025), 24–25, https://www.gov.ls/download/draft-artificial-intelligence-policy_1-0/

[72] Ministry of Digital Transformation, Innovation and Modernization of Administration, Islamic Republic of Mauritania, The National Artificial Intelligence Strategy of Mauritania 2025–2029 (2024), 18–20, https://mtnima.gov.mr/wp-content/uploads/2024/07/strategie-EN-Final-26-07-2024-.pdf

[73] Department of Communications and Digital Technologies, Republic of South Africa, National Artificial Intelligence Policy Framework (2024), 2, 9–10

### ***3.1.2 Energy Infrastructure and AI Readiness***

Discussions on energy currently occupy a critical place in the global AI policy agenda. Yet, the absence of comprehensive energy infrastructure planning is a gap that can be observed in nearly all 16 strategies reviewed. In 2024, worldwide electricity consumption from data centres reached approximately 415 terawatt-hours, accounting for about 1.5% of global electricity consumption, after demand grew at 12% per year annually since 2017.[74] This contrasts with the wider infrastructure constraints on the continent, with about 581 million people in sub-Saharan Africa still lacking access to electricity in 2023.[75]

Despite the power limitations, many of the strategies analysed set ambitious AI infrastructure targets without considering how to overcome the energy deficits. South Africa’s 2024 AI policy framework, for instance, calls for robust supercomputing infrastructure and investment in 4G, 5G and high-capacity fibre networks, but its digital-infrastructure pillar does not deal with electricity supply, grid capacity or the energy requirements of the proposed computing systems.[76] This omission is particularly notable given South Africa’s recent experience of load shedding and the wider energy constraints that weighed on economic growth in 2023.[77] Nigeria and Kenya provide more explicit, although still limited, treatment of the issue. Nigeria’s AI strategy proposes powering AI clusters with clean or sustainable energy and limiting their reliance on the national grid to less than 50% of each cluster’s electricity requirements, identifying inconsistent power supply as hindering AI scalability and infrastructure investment.[78] Kenya also calls for increased green-energy supply for AI infrastructure, a review of power supply to digital infrastructure, and monitoring of the proportion of green energy powering data centres.[79] While these provisions go beyond broad statements of environmental intent, they provide limited detail on the additional generation required or the sequencing of energy expansion alongside planned compute capacity.

Kenya’s cancellation of its USD 1 billion data centre infrastructure partnership with Microsoft and G42 due to its inability to meet up with the data centre’s 1 GW energy requirement (approximately one-third of Kenya’s national grid) is illustrative of this challenge.[80]

---

[74] International Energy Agency, ‘Energy and AI – Executive Summary’ (2025) https://www.iea.org/reports/energy-and-ai/executive-summary

[75] Tony Fujs, Haruna Kashiwase, and Maarten Lambrechts, ‘Access to Electricity: Who Remains Without Power?’, Atlas of Global Development, World Bank (2026) https://data360.worldbank.org/en/atlas/electricity-access/

[76] Department of Communications and Digital Technologies, South Africa, National Artificial Intelligence Policy Framework, 9

[77] South African Reserve Bank, Quarterly Bulletin (March 2024), no. 311, https://www.resbank.co.za/en/home/publications/publication-detail-pages/quartery-bulletins/quarterly-bulletin-27-publications/2024/FullQuarterlyBulletinNo311March2024

[78] Federal Ministry of Communication, Innovation and Digital Economy, Nigeria, National Artificial Intelligence Strategy, 31, 63

[79] Ministry of Information, Communications and the Digital Economy, Kenya, Kenya Artificial Intelligence Strategy 2025–2030, 70

[80] Georgia Butler, ‘Microsoft and G42 Data Center in Kenya Stalled Due to Lack of Power Capacity’, Data Center Dynamics (7 May 2026), https://www.datacenterdynamics.com/en/news/microsoft-and-g42-data-center-in-kenya-stalled-due-to-lack-of-power-capacity/

### *3.1.3 Local Datasets and Language Representation*

Widely used large language models continue to perform unevenly across many African languages owing to the limited representation of African languages and data in training and evaluation datasets.[81] However, a growing body of African-led work is dealing with this gap by creating local language text and speech datasets and developing more representative benchmarks that use locally collected data to adapt models to African contexts.[82] These initiatives remain uneven in linguistic and geographic coverage, and sustained investment in locally governed data resources is needed.

Several strategies acknowledge this gap, and some present it as an actionable policy problem that requires investment and governance obligations. Ghana sets a target of curating one trillion tokens of Ghanaian data by 2030 and proposes dedicated grants for creating and annotating datasets across sectors including health, agriculture and education. A separate local language workstream would fund the collection, transcription and labelling of material drawn from oral histories, traditional media and community interactions. It also proposes common annotation standards and a collaboration between linguists, AI researchers and local communities to support Ghanaian-language tools and models for natural language processing, and to train developers working with these resources.[83]

Kenya’s strategy also calls for datasets that reflect Kenya’s demographic, environmental and economic contexts, although its language provisions are less operational. The strategy proposes national protocols for data collection, cleaning, validation and integration, alongside local data laboratories that would make clean and validated datasets available to researchers and developers.[84] Nigeria’s strategy also considers locally grounded data more directly than the development of local language resources. It calls for AI tools and solutions that reflect Nigeria’s social context and cultural diversity and proposes recognised AI data-quality standards across sectors and an Open Data Initiative intended to expand access to public- and private-sector data.[85] Subsequent implementation has gone further than the strategy document prescribes: in September 2025, the government launched N-ATLAS, an open-source multilingual model that initially supports Yoruba, Hausa, Igbo and Nigerian-accented English as part

---

[81] Jessica Ojo, Odunayo Ogundepo, Akintunde Oladipo, Kelechi Ogueji, Jimmy Lin, Pontus Stenetorp, and David I. Adelani, ‘Afrobench: How Good Are Large Language Models on African Languages?’ In Association for Computational Linguistics (ed.) Findings of the Association for Computational Linguistics: ACL 2025 (Vienna: Association for Computational Linguistics, 2025), 19048–19095, https://doi.org/10.18653/v1/2025.findings-acl.976

[82] Examples include Masakhane, LelapaAI, AI4D African Languages Lab, LINGUA Africa, HausaNLP, among others

[83] Ministry of Communication, Digital Technology and Innovations, Ghana, National Artificial Intelligence Strategy, 52, 62

[84] Ministry of Information, Communications and the Digital Economy, Kenya, Kenya Artificial Intelligence Strategy 2025–2030, 59, 66, 73

[85] Federal Ministry of Communications, Innovation and Digital Economy, Nigeria, National Artificial Intelligence Strategy, 12, 38–40

of a broader effort to preserve Nigeria’s linguistic diversity.[86]

Côte d’Ivoire and Zimbabwe place greater emphasis on the relationship between data, language and cultural knowledge, but less on delivery mechanisms. Côte d’Ivoire proposes sectoral databases and data systems adapted to the Ivorian context and calls for AI to support the preservation of local knowledge and languages.[87] Zimbabwe proposes a community-level framework for protecting indigenous knowledge and local languages as explicit data governance obligations, and a national reward system for digitising indigenous knowledge.[88] Many other strategies make general references to data infrastructure or data governance but do not give the same level of attention to creating local datasets or language resources.

### *3.1.4 Digital Inclusion and the Connectivity Gap*

A report in 2026 by GSMA notes that 63% of Africa’s population lives within mobile broadband coverage but remains offline, compared to 9% without coverage at all. This indicates that infrastructure coverage alone is insufficient to close the digital divide; device affordability, gaps in digital literacy and wider social constraints continue to limit internet adoption.[89]

As African governments expand their digital policy agendas from foundational connectivity and digitisation to AI strategies, a critical question is whether national AI strategies adequately deal with the connectivity and inclusion gaps that shape who can participate in the digital economy. Some strategies acknowledge the need to tackle the digital divide, but very few propose actionable mechanisms to deal with it. South Africa’s AI policy framework acknowledges the digital divide as a barrier to equitable AI adoption and calls for investment in fundamental digital infrastructure but does not specify financing sources or measurable connectivity targets.[90] Ethiopia also identifies weaknesses in digital and data infrastructure and calls for infrastructure to be prioritised in areas with insufficient services, as well as for fair access to AI technologies and digital infrastructure. However, it provides limited detail on how digitally excluded populations would be connected to the AI ecosystem.[91]

---

[86] Federal Ministry of Communications, Innovation and Digital Economy, Nigeria, ‘Nigeria Launches Landmark AI Model Powered by Awarri to Advance Languages and AI at Scale’ (21 September 2025) https://fmcide.gov.ng/nigeria-launches-landmark-ai-model-powered-by-awarri-to-advance-languages-and-ai-at-scale/

[87] Ministère de la Transition Numérique et de la Digitalisation, Côte d’Ivoire, Stratégie nationale de l’intelligence artificielle: SNIA 2030, 11, 24–26

[88] Ministry of ICT and Postal and Courier Services, Zimbabwe, Zimbabwe National Artificial Intelligence (AI) Strategy, 29, 32–33, 36

[89] GSMA, ‘The Mobile Economy Africa 2026’ (2026) 2, 5, 25. https://www.gsma.com/solutions-and-impact/connectivity-for-good/mobile-economy/wp-content/uploads/2026/06/The-Mobile-Economy-Africa-2026.pdf

[90] Department of Communications and Digital Technologies, South Africa, National Artificial Intelligence Policy Framework, 7–9

[91] Ministry of Innovation and Technology, Ethiopia, National Artificial Intelligence Policy, 55–56

On the other hand, Nigeria, Côte d’Ivoire and Egypt provide comparatively specific connections between AI adoption and connectivity policy. Nigeria connects AI adoption with its existing National Broadband Plan, setting specific targets of 25 Mbps in urban areas and 10 Mbps in rural areas, and explicitly frames broadband attainment as pivotal to AI development.[92] Côte d’Ivoire proposes the extension of high-speed telecommunications networks to underserved areas and states that digital infrastructure should be affordable and accessible to schools, hospitals, small businesses and local communities.[93] Egypt also identifies regional network collaboration as part of its infrastructure agenda to support more seamless connectivity and reduce urban–rural and interregional digital divides.[94]

## 3.2 Economic Development

Consistent with the African Union’s continental AI strategy, African governments are presenting AI as an important driver of the Union’s Agenda 2063 and of the sustainable development goals.[95] Across the strategies, AI is framed as an economic catalyst that can help diversify the economy, increase productivity growth, and create new jobs and opportunities. The AfDB projects that AI deployment could generate up to USD 1 trillion in additional GDP for Africa by 2035, given the necessary conditions such as data availability, compute infrastructure, skills, governance and financing.[96]

Most strategies present AI as a driver of productivity but rarely explain the mechanism through which these gains will translate into inclusive economic development. The dominant assumption is that investment in AI skills and digital infrastructure will generate new opportunities over time. However, in labour markets where informality remains dominant and digital access is uneven, countries would also need to define mechanisms to ensure that productivity gains from AI-enabled tools reach informal enterprises and marginalised communities.

### *3.2.1 Economic Policy Approach*

The economic development commitments in the strategies reviewed place stronger emphasis on building AI capability than on creating sustained demand for AI adoption. Governments prioritise supply-side policies, including skills, infrastructure, research capacity and investment support, while giving less attention to the mechanisms that determine whether institutions can adopt AI to generate economic value. For instance, Côte d’Ivoire proposes R&D tax credits and temporary tax exemptions for AI start-ups.[97]

[92] Federal Ministry of Communications, Innovation and Digital Economy, Nigeria, National Artificial Intelligence Strategy, 19

[93] Ministère de la Transition Numérique et de la Digitalisation, Côte d’Ivoire, Stratégie nationale de l’intelligence artificielle: SNIA 2030, 21–22

[94] National Council for Artificial Intelligence, Egypt, Egypt National Artificial Intelligence Strategy: Second Edition, 69–70

[95] African Union, Continental Artificial Intelligence Strategy, 3–4

[96] African Development Bank Group, Africa’s AI Productivity Gain, 9, 16

[97] Ministère de la Transition Numérique et de la Digitalisation, Côte d’Ivoire, Stratégie nationale de l’intelligence artificielle: SNIA 2030, 29

Nigeria also proposes a ‘Pioneer status for AI’ to provide tax breaks and other incentives to investments in critical infrastructure such as edge-computing stations and high-performance computing data centres.[98] However, the underlying Pioneer Status Incentive was repealed and replaced by the Economic Development Tax Incentive from 1 January 2026. The replacement framework provides tax credits for qualifying capital expenditure in data centres and other digital infrastructure, although eligibility depends on the applicable priority-sector classification, investment threshold and approval requirements.[99] This emphasis on supply-side policies partly reflects the stage of the innovation cycle in which many African countries are operating: early stage innovation requires foundational investment in research, infrastructure and skills to build capacity.

However, demand-side interventions such as targeted public procurement and sectoral integration can provide direct incentives for innovation by establishing clear pathways for public institutions, businesses and government agencies to adopt and scale AI solutions.[100]

A few countries such as Ghana, Kenya and Zimbabwe set out public procurement mechanisms. Ghana proposes using government procurement in the public sector as a demand driver by introducing start-up-friendly tenders and revised contracting frameworks that support the co-creation of intellectual property,[101] while Kenya recommends revising public procurement regulations to drive government adoption of locally developed AI products and incentivise markets to promote their adoption and commercialisation.[102] In a slightly different approach, Zimbabwe provides pre-commercial procurement mechanisms, positioning the government as an early customer for locally developed AI and supporting their testing in real-world settings.[103] Across most of the other strategies, procurement is not proposed as a systematic demand-side instrument; limited detail is provided on how government purchasing power would support the adoption and scaling of domestic AI solutions.

The limited distinction between firms in the formal and informal economy also illustrates wider gaps in the strategies’ approach to inclusive economic development. Although approximately 83.1% of employment in Africa is informal, a lot of the policy support is directed towards building AI start-ups and innovation ecosystems, with less detail on how existing micro, small and medium enterprises (MSME) and informal workers would integrate AI into their ordinary economic activities.[104]

[98] Federal Ministry of Communications, Innovation and Digital Economy, Nigeria, National Artificial Intelligence Strategy, 32

[99] Nigerian Investment Promotion Commission, ‘Pioneer Status Incentive (PSI)’ (n.d.) https://nipc.gov.ng/services/psi (accessed 3 August 2026); Nigerian Investment Promotion Commission, ‘Information & Communication Technology’ (n.d.) https://nipc.gov.ng/sectors/ict. (accessed 1 September 2026)

[100] OECD, Demand-Side Innovation Policies (2011), 9–11, 31–32, https://www.oecd.org/content/dam/oecd/en/publications/reports/2011/05/demand-side-innovation-policies_g1g12ddf/9789264098886-en.pdf

[101] Ministry of Communication, Digital Technology and Innovations, Ghana, National Artificial Intelligence Strategy, 32, 78–79

[102] Ministry of Information, Communications and the Digital Economy, Kenya, Kenya Artificial Intelligence Strategy 2025–2030, 75

[103] Ministry of ICT and Postal and Courier Services, Zimbabwe, Zimbabwe National Artificial Intelligence (AI) Strategy, 32, 36

### *3.2.2 Research Ambitions and Institutional Capacity*

A recurring proposal across the strategies is the creation or expansion of dedicated structures for AI research. Many strategies include measures to strengthen domestic research capacity, such as creating national AI laboratories, innovation hubs or centres of excellence, but they differ in how thoroughly they deal with the needed funding, talent pipelines and underlying infrastructure. Certain countries, including Egypt, Nigeria and Ethiopia, leverage existing public institutions alongside plans for further expansion. Egypt’s national strategy builds on the Applied Innovation Centre (founded in 2020) while proposing the establishment of a National AI Lab by 2030, and calls for a national AI fund estimated between USD 430 million and 860 million, with an added goal of doubling annual AI publications to 6,000.[105] In Nigeria, the National Centre for Artificial Intelligence and Robotics has operated as a government research facility since 2020, and the Nigeria AI strategy outlines plans for nationwide AI Centres of Excellence and Deep Tech Accelerators.[106] Meanwhile, Ethiopia aims to establish itself as a regional hub for AI R&D through a proposed African centre of excellence, while assigning the Ethiopian Artificial Intelligence Institute, the Ministry of Innovation and Technology and Ethio Telecom roles in supporting AI infrastructure development.[107]

Other countries have detailed institutional frameworks to improve research capacity, and specify at least a combination of funding mechanisms, partnerships, new institutional structures and measurable outputs. For instance, Zimbabwe commits to establishing two National AI Centres of Excellence by 2028, supporting doctoral and postdoctoral study and funding advanced researchers.

by 2028, supporting doctoral and postdoctoral study and funding advanced researchers. It also proposes a competitive grant scheme through the National Research Fund and identifies performance indicators covering peer-reviewed publications, patents, research financing and the establishment of recognised research centres.[108] Kenya also proposes AI

[104] International Labour Organization, Overview of the Informal Economy in Africa (2025), 1, https://www.ilo.org/sites/default/files/2025-02/Africa_Informality%20Regional%20statistical%20profile.pdf

[105] National Council for Artificial Intelligence, Egypt, Egypt National Artificial Intelligence Strategy: Second Edition, 7–8, 75–76, 81–82, 89–90

[106] Federal Ministry of Communications, Innovation and Digital Economy, Nigeria, National Artificial Intelligence Strategy, 15, 36–37

[107] Ministry of Innovation and Technology, Ethiopia, National Artificial Intelligence Policy, 45, 63

[108] Ministry of ICT and Postal and Courier Services, Zimbabwe, Zimbabwe National Artificial Intelligence Strategy 2026–2030, 20–21, 32

research centres of excellence and innovation clusters across different regions, supported by partnerships between universities, industry and government. Its implementation framework identifies expected outputs, including publications, intellectual-property registrations, locally developed models and operational AI start-ups.[109] Tanzania proposes enhanced funding mechanisms, improved research facilities, AI innovation hubs and a one-stop centre for researchers and innovators, while Libya’s strategy is less institutionally specific but calls for support for AI research through competitive grants and funding for specialised AI research centres, alongside scholarships and training support.[110]

A recurring gap in the strategies’ discussion of research and innovation is that while most strategies mention computing resources, infrastructure deficits, data or talent gaps elsewhere in the document, these are rarely discussed in the operational plans for the research institutions being proposed. The strategies generally provide more detail on the centres, laboratories and funding mechanisms to be established than on how individual institutions will secure recurrent financing, allocate access to computing resources and datasets, recruit and retain researchers, or coordinate

### *3.2.3 Research Commercialisation and Domestic Capability*

The long-term viability of AI research capacity also depends on the commercialisation of research and the domestic ability to develop new technologies further. National strategies address these issues mostly through proposed collaboration between universities, government and industry, intellectual property arrangements, and efforts to expand geographic access to research and innovation. For instance, Mauritius proposes regional digital fabrication laboratories and mobile innovation units that would connect university research with local firms and start-ups through applied projects and proof-of-concept testing. It also proposes incubators, accelerators and a National AI Innovation Fund that would support projects from product development through commercialisation and international expansion, alongside intellectual property development agreements among the proposed forms of industry research collaboration.[111] Nigeria also proposes a Sustainable Applied AI Partnership Platform that would bring universities, industry, government and civil society together to pool resources and co-develop commercially viable solutions to social and institutional problems, and a Nigerian AI Partnership for Commercialisation

[109] Ministry of Information, Communications and the Digital Economy, Kenya, Kenya Artificial Intelligence Strategy 2025–2030, 73

[110] Ministry of Communication and Information Technology, Tanzania, The Tanzania National Artificial Intelligence Strategy Framework – Draft, 29–30; General Information Authority, Libya, National Artificial Intelligence Strategy in the State of Libya, 18–20, 40

[111] Ministry of Information Technology, Communication and Innovation, Mauritius, AI for Mauritius (AIM), 34

Excellence that would connect researchers with entrepreneurs and investors to bring those solutions to market, while Deep Tech AI Accelerators would provide concentrated support and resources to high-potential start-ups.[112]

Egypt proposes strengthening the connection between research and industry through industry-funded laboratories and technology transfer offices in at least five universities.[113] These structures strengthen links between researchers and industry. Kenya and Zimbabwe give greater attention to building demand for locally developed technologies. Kenya proposes incentives for local and regional markets to purchase domestic AI products and a review of public-procurement regulations so that the government gives priority to locally developed solutions.[114] Zimbabwe proposes that the government act as an initial customer through pre-commercial procurement, allowing technologies developed by domestic research institutions to undergo practical testing.[115]

Regarding constraints in technical skills, infrastructure and local research capabilities, several national strategies also emphasise strategic international partnerships. For instance, Nigeria outlines plans for an AI Synergy Alliance or a National AI Collaboration Office to establish a formal alliance with leading global AI research institutions and companies and facilitate partnerships with international AI stakeholders.[116]

Ethiopia also proposes enabling domestic researchers to undertake joint research, experience sharing and technology transfer with foreign researchers.[117] Zimbabwe envisages R&D partnerships connecting its universities with international research institutions and domestic industries, while Mauritius proposes attracting international researchers to work with local institutions and start-ups on applied research, co-development and mentorship.[118]

Existing initiatives provide some indication of what these partnerships contribute in practice. In Nigeria, Cisco has supported capacity building at the National Centre for Artificial Intelligence and Robotics, and Google established a NGN 100 million (USD 75’560) fund providing ten Nigerian AI start-ups with finance, technical tools, mentorship and international networks.[119] Microsoft has also worked with the federal government on connectivity, digital skills and applied uses of AI in public institutions.[120] In South Africa, Microsoft has invested ZAR 5.4 billion (USD 333.3 million) in cloud and AI infrastructure, and separate agreements between the South African Department of Higher Education and Training and Microsoft and Google covering AI and digital skills training, curriculum development, educator training, professional certification and access to technical tools. [121]

---

[112] Federal Ministry of Communications, Innovation and Digital Economy, Nigeria, National Artificial Intelligence Strategy, 33–36

[113] National Council for Artificial Intelligence, Egypt, Egypt National Artificial Intelligence Strategy: Second Edition, 75–76

[114] Ministry of Information, Communications and the Digital Economy, Kenya, Kenya Artificial Intelligence Strategy 2025–2030, 74–75

[115] Ministry of ICT and Postal and Courier Services, Zimbabwe, Zimbabwe National Artificial Intelligence (AI) Strategy, 32

[116] Federal Ministry of Communications, Innovation and Digital Economy, Nigeria, National Artificial Intelligence Strategy, 33–34

[117] Ministry of Innovation and Technology, Ethiopia, National Artificial Intelligence Policy, 49–50

[118] Ministry of ICT and Postal and Courier Services, Zimbabwe, Zimbabwe National Artificial Intelligence (AI) Strategy, 33; Ministry of Information Technology, Communication and Innovation, Mauritius, AI for Mauritius (AIM), 60–61

[119] Currency conversion calculated on 10 September 2026

These partnerships bring capital, compute and technical expertise, but lasting domestic capability depends on what local institutions retain from them. Domestic absorptive capacity, including skilled personnel, research networks and links between universities and firms, is required to generate continuing benefits and technology diffusion.[122] The strategies and publicly available descriptions of existing partnerships provide limited detail on how jointly developed intellectual property will be owned or licensed, whether domestic institutions will retain access to models, data and technical systems, how local researchers will participate, or who will maintain and develop the technology after external support ends.

## 3.3 Governance and Ethics

Governance and ethics are consistently identified as priorities across the AI strategies but generally lack the same level of operational detail found in sections dedicated to skilling, economic development or infrastructure. Most strategies adopt internationally recognised principles drawn from global AI governance frameworks, including UNESCO’s Recommendation on the Ethics of Artificial Intelligence, which is referenced by 10 out of the 16 strategies.[123] However, this convergence towards a common responsible AI language does not extend to implementation, and many of the strategies analysed make high-level commitments without clearly defining how governance objectives will be put into practice.

Strong reference to global frameworks aligns with the preference for soft regulations in AI governance globally. It also reflects the early stage of AI policy development in many of the countries analysed. Generally, African governments are focused on promoting AI adoption and innovation without adopting regulatory frameworks that may be viewed as overly restrictive or difficult to enforce given current institutional capacity. The 2026 Global Index on Responsible AI finds that 78% of responsible AI frameworks in the Global South are non-binding, compared with 42% in the Global North. The African average overall score in the Index is also higher in areas related to capacity building, such as AI literacy, reskilling and upskilling initiatives, and public sector skills development, compared to metrics related to accountability and ethics such as public disclosure of government algorithms, gender equality, environmental impact, and AI impact assessment, among others.[124]

---

[120] Federal Ministry of Communications, Innovation and Digital Economy, ‘Dr Tijani Wraps Up Artificial Intelligence Strategy Workshop; Announces Groundbreaking Partnerships with Cisco, 21st Century Technologies, Others’ (19 April 2024), https://fmcide.gov.ng/hon-minister-dr-bosun-tijani-wraps-up-artificial-intelligence-strategy-workshop-announces-groundbreaking-partnerships-with-cisco-21st-century-technologies-others/;
Federal Ministry of Communications, Innovation and Digital Economy, ‘NCAIR Collaborates with Google to Launch AI Fund Towards Empowering Local Startups’ (10 September 2024) https://fmcide.gov.ng/ncair-collaborates-with-google-to-launch-ai-fund-towards-empowering-local-startups/

[121] Currency conversion calculated on 10 September 2026. Department of Communications and Digital Technologies, South Africa, National Artificial Intelligence Policy Framework, 9; Julia Boltt, ‘Microsoft Invests an Additional ZAR 5.4bn in South Africa and Launches Youth Certification Programme for High-Demand Digital Skills’, Microsoft (6 March 2025), https://news.microsoft.com/source/emea/features/microsoft-invests-zar-5-4bn-in-south-africa/;
Government Communication and Information System, ‘DHET, Microsoft SA Signs Agreement to Boost AI and Digital Skills’, SA News (8 October 2025), https://www.sanews.gov.za/south-africa/dhet-microsoft-sa-signs-agreement-boost-ai-and-digital-skills

[122] OECD, ‘International Technology Transfer Policies’, TAD/TC/WP(2018)8/FINAL (14 January 2019), 9–10, https://one.oecd.org/document/TAD/TC/WP(2018)8/FINAL/En/pdf

[123] UNESCO, ‘Recommendation on the Ethics of Artificial Intelligence’ (adopted 23 November 2021), https://unesdoc.unesco.org/ark:/48223/pf0000381137

As AI-enabled public services are increasingly deployed across the continent, it is important to ensure that ethical commitments in national AI strategies are further translated into binding legislation and oversight mechanisms, which provide the strongest forms of protection from AI harms.

### *3.3.1 Governance and Ethics*

Across the strategies analysed, AI governance is mostly framed by a soft regulation approach that emphasises responsible AI through ethical principles rather than binding regulation.[125] These non-binding instruments often articulate principles related to transparency, inclusion, fairness, accountability and human oversight, signalling alignment with global norms through international frameworks such as the UNESCO Recommendation on the Ethics of AI and the OECD AI Principles. This approach can support rapid innovation and international cooperation; however, it raises concerns about the enforceability of ethical standards, where ethical declarations are not accompanied by oversight powers or accountability mechanisms.

In several of the strategies, ethical principles appear through ethics charters, responsible AI guidelines or ethics commissions with limited detail on the enforcement powers of the proposed instruments. For instance, Libya adopted a separate National Charter for Artificial Intelligence Ethics in June 2026. The charter establishes principles including justice, transparency, accountability, digital rights and human oversight, but the official announcement does not identify an independent enforcement agency.[126]

South Africa’s 2024 AI policy framework also relies heavily on the language of ethical AI, transparency and accountabilit, but remains oriented towards principles and standards rather than an operational enforcement regime.[127] Nigeria sets out a broader group of proposed instruments including an AI Ethics Expert Group or National AI Ethics Commission, national ethical principles, an ethics assessment framework, and an AI Governance Regulatory Body with responsibility for compliance and dispute resolution.[128]

[124] Rachel Adams, Fola Adeleke, Ayantola Alayande, Selamawit E. Abdella, Ana Florido, Nicolás Grossman and Leah Junck, ‘Global Index on Responsible AI: 2026 Report’ (2026) https://arxiv.org/abs/2607.14782

[125] ‘Soft regulation’ is used here to refer to policy approaches that rely primarily on ethical principles, guidance, voluntary standards, capacity building, and institutional coordination, rather than binding AI-specific legal obligations

[126] Libya General Information Authority, ‘Libya Adopts the Ethical Charter and Artificial Intelligence Strategy with a 2030 Vision and Ambitious Goals’ (2 June 2026), https://www.gia.gov.ly/en/2026/06/02/libya-adopts-the-ethical-charter-and-artificial-intelligence-strategy-with-a-2030-vision-and-ambitious-goals/

Some other countries place greater emphasis on a central coordinating institution. For instance, Ghana proposes establishing an independent Responsible AI Authority during the first year of its strategy. The authority would coordinate implementation, monitor progress and promote responsible AI development, with the Data Protection Commission initially acting as an institutional home.[129] Rwanda recommends creating a Responsible AI Office (now replaced with the National Artificial Intelligence Agency) within the Ministry of ICT and Innovation to coordinate implementation and monitoring across public and private institutions.[130] Lesotho provides more detail about the structure through which its commitments would be implemented. Its policy assigns separate functions to the responsible ministry, a proposed regulator and a multi-stakeholder Data and AI Committee. It also calls for independent ethics boards, risk assessment and mitigation protocols for systems used in areas such as healthcare, finance and public safety, and regular audits and reporting by organisations deploying AI.[131]

Although a few countries are moving from national AI strategies towards legislative or quasi-legislative frameworks that would make AI governance commitments more enforceable (see Section 2.4), most of these remain as drafts.

### ***3.3.2 Human Rights and Remedies***

AI systems can impact a wide range of human rights, and it is of fundamental importance for AI governance frameworks to be designed and implemented in a way that minimises harm to individual rights. Several of the strategies recognise privacy, non-discrimination and human dignity as principles of responsible AI, but only a few of them specify how these rights will be protected in practice. AI systems used in credit scoring, welfare allocation, healthcare, education or hiring can affect whether people access essential services or economic opportunities and require procedural safeguards that move beyond general commitments to fairness or transparency. International human rights frameworks recognise these as essential safeguards, particularly where public authorities or biometric data are involved.[132] This gap in AI safeguards is visible in the rapid deployment of AI-powered surveillance being incorporated into public security infrastructure across parts of the continent. A 2026 study by the Institute of Development Studies and the African Digital Rights Network estimated that at least 11 African governments have spent more than USD 2 billion on surveillance infrastructure using AI-powered cameras, biometric data collection and facial recognition. These deployments raise human rights concerns, especially because high-risk surveillance systems are often embedded in public-security infrastructure. For instance, Nigeria has a USD 470 million public-security communications project involving 2,000 cameras in Lagos and Abuja, while Egypt’s New Administrative Capital has a network of more than 6,000 cameras connected to a command-and-control centre.[133]

[127] Department of Communications and Digital Technologies, South Africa, National Artificial Intelligence Policy Framework, 5, 14–16

[128] Federal Ministry of Communications, Innovation and Digital Economy, Nigeria, National Artificial Intelligence Strategy, 43–46

[129] Ministry of Communication, Digital Technology and Innovations, Ghana, National Artificial Intelligence Strategy, 34–35

[130] Ministry of ICT and Innovation, Rwanda, The National AI Policy, 16

[131] Ministry of Information, Communications, Science, Technology and Innovation, Kingdom of Lesotho, Artificial Intelligence Policy, 16–22

[132] Office of the United Nations High Commissioner for Human Rights, The Right to Privacy in the Digital Age, A/HRC/48/31 (13 September 2021), paras. 20, 37, 39, 42–44, and 59(c), (g)–(h), https://www.ohchr.org/en/calls-for-input/2021/right-privacy-digital-age-report-2021

Most of the strategies analysed in this report do not directly mention this existing surveillance infrastructure. References to privacy, transparency and responsible use in the strategies are rarely connected to the procurement or deployment of facial recognition, biometric identification and other high-risk security systems. Ethiopia’s policy proposes AI-enabled road surveillance and security monitoring in major cities, while separately acknowledging the danger of unwanted surveillance and the need to protect personal data. However, the policy does not discuss how these commitments will be actioned through a defined process for authorisation, oversight and redress.[134] Zimbabwe states that AI used in defence and security should comply with the Constitution, data-protection legislation and international human rights standards. This establishes a clearer constraint, but the strategy provides little detail on how compliance would be assessed or violations remedied.[135]

Across the strategies, human rights are expressed as responsible AI principles rather than rights that individuals can exercise. The practical protection of human rights will depend on whether those standards are connected to procurement rules, impact assessment, independent oversight and accessible routes through which remedies can be obtained. These connections are particularly important in public-sector and security applications, where people may have little choice about whether they are subject to the impacts of AI systems.

[133] Jake Okechukwu Effoduh and Odeh Friday, ‘Smart City Surveillance in Nigeria’, in Wairagala Wakabi and Tony Roberts (eds) Smart City Surveillance in Africa: Mapping Chinese AI Surveillance across 11 Countries (Brighton: Institute of Development Studies, 2026), 173–175; Afef Abrougui, ‘Smart City Surveillance in Egypt’, in Wairagala Wakabi and Tony Roberts (eds) Smart City Surveillance in Africa: Mapping Chinese AI Surveillance across 11 Countries (Brighton: Institute of Development Studies, 2026), 75–76

[134] Ministry of Innovation and Technology, Ethiopia, National Artificial Intelligence Policy, 42, 51–52

[135] Ministry of ICT and Postal and Courier Services, Zimbabwe, Zimbabwe National Artificial Intelligence Strategy, 26

## 3.4 Human Capital and Education

The African Union’s Continental AI Strategy frames AI talent and skills as one of the core capabilities required for Africa to benefit from AI. It recommends going beyond technical training alone to developing AI curricula for basic and higher education, investing in training for educators, attracting and retaining AI talent within Africa, and ensuring that women, persons with disabilities and rural and underserved communities are not excluded from AI-enabled opportunities.[136]

The national AI strategies reviewed broadly resemble this continental framing, with varying levels of specificity on how such skills programmes will be implemented or translated into local jobs or innovation. Most countries recognise that technical skills are needed for AI adoption, and many include commitments to AI training and upskilling. Several of the strategies identify numerical targets, named institutions, pathways to job creation, and inclusion mechanisms, while a few others discuss capacity building as a general aspiration without specifying how training commitments would be realised through numerical targets, financial goals and oversight institutions.

### *3.4.1 Human Capital and Education*

AI literacy and workforce development consider different aspects of AI education. The Global Index on Responsible AI (2026) defines AI literacy as the ability to understand, critically evaluate and use AI, and examines its incorporation into primary, secondary and tertiary education alongside informal learning for the wider public. Reskilling and upskilling are more directly concerned with the workforce, wherein upskilling initiatives help workers develop the competencies they require as AI changes their existing work, while reskilling prepares them for new or substantially altered roles.[137] The strategies often place these measures together under broad commitments to education, training or capacity building, but they require different target groups, delivery institutions and measures of success.

AI literacy is a critical need in Africa’s AI human capital development agenda. According to a GSMA 2026 study, about 63% of Africans covered by mobile broadband are still not using the internet, with device affordability and digital skills as the major barriers to adoption.[138] This digital skills gap is exacerbated by the gap between the pace of AI development and formal education systems. Schools and universities across the continent face challenges with aligning with advancements in cutting-edge technologies.

Several strategies propose integrating AI into formal education, ensuring that training reflects what employers actually need. Zimbabwe identifies the potential to co-create curricula with the private sector and proposes industry-led skills academies focused on practical, work-ready training, while South Africa’s National AI Policy Framework calls for AI integration into education and for academia–industry partnerships that support real-world AI application training.[139] Egypt proposes an AI talent-management and certification programme to define and recognise AI capabilities, while Nigeria focuses more broadly on AI skills development, curriculum reform, teacher-training and reskilling initiatives, rather than a clearly defined national AI certification system.[140]

[136] African Union, ‘Continental Artificial Intelligence Strategy: Harnessing AI for Africa’s Development and Prosperity’ (2024), 4–5, https://au.int/sites/default/files/documents/44004-doc-EN-_Continental_AI_Strategy_July_2024.pdf

[137] See Global Index on Responsible AI, ‘Indicators – Labour and Skills’, https://www.global-index.ai/indicators

[138] GSMA, ‘The Mobile Economy Africa’, 2, 5, 25

Côte d’Ivoire’s AI strategy also recognises that these applications of AI in education require widespread broadband connectivity, reliable electricity and national data infrastructure to function.[141]

Across the countries, the geographic concentration of AI training opportunities in capital cities and major urban centres means that youth in rural areas risk being excluded from the AI economy. Several African strategies further propose initiatives to ensure the inclusion of marginalised communities in AI. For example, Zimbabwe plans to use radio and national television for non-formal AI education in remote rural areas; Nigeria proposes AI Centres of Excellence to localise AI solutions and mainstream AI knowledge across urban and rural areas, while Côte d’Ivoire proposes a similar creation of regional technology clusters to balance development between urban and rural areas.[142]

AI upskilling and reskilling initiatives are largely expressed through training programmes, with several strategies detailing significant training ambitions: Ghana’s strategy aims to train one million AI-ready youth by 2033, Nigeria’s 3MTT programme targets three million digital talents, Egypt aims to develop a workforce of 30,000 domestic AI experts by 2030, and Côte d’Ivoire commits to training 5,000 young people in AI skills over five years and 500 senior executives annually.[143] Implementation data in many countries provide limited evidence of whether participants acquire specialist AI capabilities, improve their use of AI within existing occupations or obtain employment after completing a programme.

[139] Ministry of ICT and Postal and Courier Services, Zimbabwe, Zimbabwe National Artificial Intelligence (AI) Strategy, 14, 54; Department of Communications and Digital Technologies, South Africa, National Artificial Intelligence Policy Framework, 9

[140] National Council for Artificial Intelligence, Egypt, Egypt National Artificial Intelligence Strategy: Second Edition, 85–86; Federal Ministry of Communications, Innovation and Digital Economy, Nigeria, National Artificial Intelligence Strategy, 39–40

[141] Ministère de la Transition Numérique et de la Digitalisation, Côte d’Ivoire, Stratégie nationale de l’intelligence artificielle: SNIA 2030, 22, 25–26, 67–68

[142] Ministry of ICT and Postal and Courier Services, Zimbabwe, Zimbabwe National Artificial Intelligence (AI) Strategy, 54; Federal Ministry of Communications, Innovation and Digital Economy, Nigeria, National Artificial Intelligence Strategy, 35–36; Ministère de la Transition Numérique et de la Digitalisation, Côte d’Ivoire, Stratégie nationale de l’intelligence artificielle: SNIA 2030, 57

[143] Ministry of Communication, Digital Technology and Innovations, Ghana, National Artificial Intelligence Strategy, 25; National Information Technology Development Agency (NITDA), ‘Shaping the Future of Nigeria’s Digital Workforce’, https://3mtt.nitda.gov.ng/ (accessed 30 August 2026); National Council for Artificial Intelligence, Egypt, Egypt National Artificial Intelligence Strategy, 2025–2030; Ministère de la Transition Numérique et de la Digitalisation, Côte d’Ivoire, Stratégie nationale de l’intelligence artificielle: SNIA 2030, 57, 66

Nigeria’s 3MTT, the continent’s most ambitious skills initiative, has enrolled hundreds of thousands of participants and attracted substantial private sector support.

The programme covers twelve technical fields, with AI and machine learning as one of them, making it a broad digital-workforce initiative rather than an exclusively AI-focused programme. Public programme materials report 1.87 million people registered, and more than 160,000 fellows trained. The programme has also established placement and employer networks offering jobs, internships and apprenticeships.[144] There is, however, less publicly available information on employment outcomes, job quality and the duration of employment that would allow an assessment of whether the programme is creating a sustainable pipeline of technical talent.

The gender gap in the AI workforce is significant, with women making up just 30% of the AI and data workforce globally.[145] A study by the Centre for Intellectual Property and Information Technology Law at Strathmore University of 160 AI companies across 21 African countries found that women made up 29% of the AI workforce represented in its sample.[146] However, the strategies respond to this gap unevenly. Nigeria’s strategy aims to equip at least 70% of the young workforce with AI-related skills and knowledge, including 50% of women and meaningful representation of persons with disabilities.[147] Côte d’Ivoire also frames women, youth and vulnerable populations as priority beneficiaries of equitable access to AI technologies, and proposes scholarships for women and underrepresented groups, as well as programmes to empower women and youth in AI.[148] Ghana integrates AI initiatives with its Girls-in-ICT programme, while Zambia prioritises STEM incentives for girls and underrepresented groups.[149] South Africa’s 2024 policy framework identifies inclusion and gender equality as principles but does not mandate gender-impact assessments for AI training programmes.[150]

The rest of the strategies, however, frame gender as an access issue rather than as a cross-cutting requirement for AI policy design and workforce development. For example, Benin’s strategy discusses human capital, training, social inclusion and end users, but does not explicitly identify women or girls as a target group for AI skills

---

[144] NITDA, ‘3MTT Partner Network’, https://3mtt.nitda.gov.ng/partnership/ (accessed 8 September 2026). The partnership page reports ‘160,000+ fellows trained across 3 cohorts, all 36 states and FCT’ and ‘over 60,000 psychometrically validated assessments at a 99.6% completion rate’.

[145] World Economic Forum, Global Gender Gap Report 2023 (2023), https://www3.weforum.org/docs/WEF_GGGR_2023.pdf

[146] Centre for Intellectual Property and Information Technology Law, Strathmore University, ‘The Artificial Intelligence Labour Gender Gap in Africa’, 1, https://cipit.strathmore.edu/wp-content/uploads/2021/03/Artificial-Intelligence-Labour-Gender-Gap-copy-1-1.pdf

[147] Federal Ministry of Communications, Innovation and Digital Economy, Nigeria, National Artificial Intelligence Strategy, 34

[148] Ministère de la Transition Numérique et de la Digitalisation, Côte d’Ivoire, Stratégie Nationale de l’Intelligence Artificielle à l’Horizon 2030, 12, 41, 46

[149] Ministry of Communication, Digital Technology and Innovations, Ghana, National Artificial Intelligence Strategy; Ministry of Technology and Science, Zambia, National Artificial Intelligence Strategy

[150] Department of Communications and Digital Technologies, South Africa, National Artificial Intelligence Policy Framework

development.[151] Rwanda frames its policy around responsible and inclusive AI, yet its skills, data, public-sector, private-sector, and ethics pillars do not translate inclusion into gender-specific targets, budgets, indicators or delivery mechanisms.[152]

### *3.4.2 AI Talent Attraction, Retention and Workforce Transition*

Beyond expanding AI literacy and general workforce skills, countries also need advanced technical and research talent capable of developing and integrating AI systems. Several strategies propose specialist training, research centres and partnerships with technology companies as ways of developing this capacity. This is already being implemented through externally supported training programmes. For instance, in Nigeria, the 3MTT programme and Data Science Nigeria launched the DeepTech_Ready programme with support from Google to provide advanced training in artificial intelligence and data science.[153] South Africa’s Department of Higher Education and Training has also entered into an agreement with Microsoft that covers AI leadership courses, digital-skills programmes and support for education-sector transformation.[154]

On the other hand, talent retention receives less systematic attention; the proposals consider moving talent across borders more than resolving the institutional and economic conditions that contribute to their departure by creating conditions under which advanced talent would remain, including sustained research funding, access to computing resources, remuneration and career progression in universities, or the availability of domestic organisations able to employ highly specialised researchers. Nigeria’s strategy explicitly identifies the loss of skilled professionals as a constraint on its AI ambitions, and proposes the Nigerian AI Talent Transfer Program, which would offer incentives and support for international AI experts to work in Nigeria.[155]

Zimbabwe proposes a more explicit diaspora engagement model through its ‘Come Home to Build’ initiative, which would allow experts abroad to contribute without relocating permanently, through fractional appointments and diaspora knowledge networks.[156] Some strategies place greater emphasis on mobility incentives. For instance, Kenya proposes simplified immigration procedures and attractive working conditions to bring foreign AI

---

[151] Ministry of Digital Affairs and Digitalisation, Benin, National Artificial Intelligence and Big Data Strategy, 8

[152] Ministry of ICT and Innovation, Rwanda, The National AI Policy, 3–7

[153] Federal Ministry of Communications, Innovation and Digital Economy, Nigeria, ‘3MTT and Data Science Nigeria Launch First Cohort of DeepTech_Ready Upskilling Programme, Supported by Google.org’ (31 January 2025), https://fmcide.gov.ng/3mtt-and-data-science-nigeria-launch-first-cohort-of-deeptech_ready-upskilling-programme-supported-by-google-org/

[154] South African Government, ‘Higher Education and Training and Microsoft SA Sign AI and Digital Skills Agreement’ (7 October 2025), https://www.gov.za/news/media-statements/higher-education-and-training-and-microsoft-sa-sign-ai-and-digital-skills

[155] Federal Ministry of Communications, Innovation and Digital Economy, Nigeria, National Artificial Intelligence Strategy, 33, 35

[156] Ministry of ICT and Postal and Courier Services, Zimbabwe, Zimbabwe National Artificial Intelligence Strategy, 44

professionals into the country.[157] Mauritius’s 2018 strategy identifies its existing Diaspora Scheme as a mechanism for attracting high-profile Mauritian professionals and recommends increasing its visibility and revising its thresholds to attract more technology entrepreneurs.[158]

Most strategies acknowledge the risk of job displacement, but the dominant response is reskilling and retraining. Côte d’Ivoire proposes short continuing-education courses, retraining scholarships and flexible programmes for workers in sectors undergoing technological change. It also envisions involving companies in designing and financing these programmes.[159] Zambia also commits to dealing with displacement through reskilling programmes and social-support mechanisms but does not define what that support would involve or how it would be delivered.[160]

A few countries such as Nigeria and Ethiopia propose more specific solutions. Nigeria proposes a horizon-scanning study to identify the industries, occupations and vulnerable groups most exposed to automation and potential job displacement. It also proposes legislative reforms and identifies retraining programmes, tailored unemployment benefits, job-sharing policies and reduced working hours as possible measures for protecting workers’ rights.[161] Ethiopia’s strategy calls for the relevant government institution to ensure the implementation of social security and work transition programmes for workers displaced by AI. It assigns the Ministry of Labour and Skills responsibility for retraining displaced workers and helping them transition into employment in other sectors.[162] Even the more developed strategies provide little information about eligibility, financing, delivery institutions or the involvement of workers in designing transition measures.

[157] Ministry of Information, Communications and the Digital Economy, Kenya, Kenya Artificial Intelligence Strategy 2025–2030, 74, 77

[158] The Working Group on Artificial Intelligence, Government of Mauritius, Mauritius Artificial Intelligence Strategy, 43

[159] Ministry of Digital Transition and Digitalisation, Côte d’Ivoire, Stratégie nationale de l’intelligence artificielle: SNIA 2030, 18

[160] Ministry of Technology and Science, Zambia, National Artificial Intelligence Strategy, 30

[161] Federal Ministry of Communications, Innovation and Digital Economy, Nigeria, National Artificial Intelligence Strategy, 44

[162] Ministry of Innovation and Technology, Ethiopia, National Artificial Intelligence Policy, 54, 60

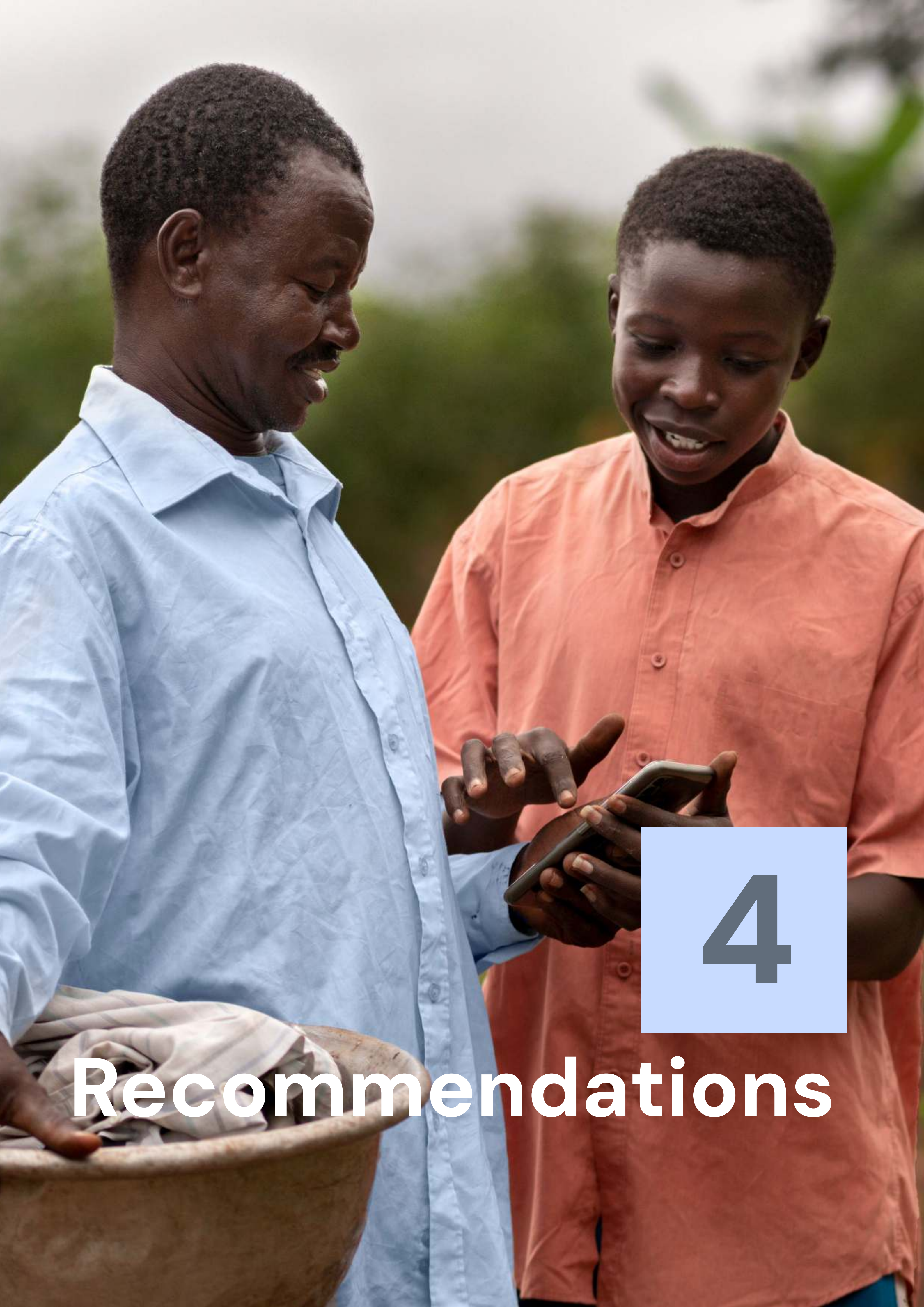

# 4

# Recommendations

Our review of 16 national AI strategies demonstrates how African governments are planning for AI development and adoption. Considerable emphasis is placed on building skills, infrastructure and research capacity, and on promoting AI adoption in priority sectors. However, the level of detail on implementation is often far less developed. Although some strategies contain stronger provisions, others provide little detail on practical arrangements for financing and delivery, widening access, governing high-impact uses of AI or connecting training commitments to labour market demand. The five recommendations below consider these gaps.

## 4.1 Publish Implementation Plans for National AI Strategies

Governments should publish an implementation plan alongside the AI strategies or in time to inform the next national budget cycle. Its purpose would be to detail responsible institutions, financing requirements, timelines and outcome indicators for policy commitments. It would also distinguish commitments that are ready for delivery from longer-term ambitions that depend on further financing, legislation or institutional preparation. The national institution coordinating AI policy should prepare the plan with the ministries responsible for finance and national planning and the public bodies expected to deliver its commitments. This would connect implementation to existing budget processes, ministerial work plans, and national performance-reporting systems.

Each policy action should be assigned to a lead institution and placed within a delivery timetable, with its financing needs and expected results recorded. The implementation plan should also make clear where delivery depends on a new budget appropriation, legislation, external financing or private-sector participation. Some countries have already published implementation plans alongside their AI strategies. For instance, Rwanda’s National AI Policy includes implementation arrangements covering outcomes, outputs, indicators, activities, responsible actors, budgets and timeframes.[163] Kenya also has a supplementary instrument that details the implementation roadmap for its 2025–2030 strategy.[164] Côte d’Ivoire organises its proposals into a phased project roadmap with performance indicators and periodic progress reports. It also provides budget estimates for some activities planned in later phases.[165] These examples show how other governments can organise broad strategic priorities into implementable actions that can be incorporated into public administration.

[163] Ministry of ICT and Innovation, Rwanda, The National AI Policy, 6–19

[164] Ministry of Information, Communications and the Digital Economy, Republic of Kenya, Kenya National AI Strategy Implementation Roadmap (2025), 22, https://ict.go.ke/sites/default/files/2025-12/Kenya%20National%20AI%20Strategy%202025-2030%20Implementation%20Roadmap.pdf

[165] Ministère de la Transition numérique et de la Digitalisation, Côte d’Ivoire, Stratégie nationale de l’intelligence artificielle: SNIA 2030, 66–70

This approach is also supported by the World Bank’s national AI strategy handbook, which recommends that implementation plans identify the actors responsible for each action, the expected outputs, the indicators used to assess progress, the delivery timetable and the resources required. It also advises governments to align monitoring arrangements with existing national systems so that reporting requirements remain proportionate to administrative capacity.[166] The African Union also recommends that member states assess implementation of their national strategies using information on budgets, funding and specific targets, supported by regular reporting on progress.[167]

Annual progress reports should be published showing implementation of AI commitments, and whether implementation and expenditure remain aligned with the original commitments. Where budget decisions or changing national priorities require revision, the reports should provide a rationale for these changes. Incorporating this monitoring mechanism directly into routine budgeting and performance management would ensure greater accountability by highlighting active commitments and surfacing those that have stalled or remained unfunded, rather than allowing them to remain perpetually on paper, unfulfilled.

## 4.2 Audit National Infrastructure Capacity and Establish Regional Sharing Arrangements

Governments should audit existing public and private infrastructure and estimate the demand required for proposed national data centres, cloud services or high-performance computing facilities. The audit should go beyond listing existing assets to establishing the computing and storage capacity they offer, how intensively that capacity is used, and whether additional use is constrained by power supply, network connectivity, maintenance or price. A perceived deficit in compute capacity may reflect a shortage of physical facilities, or it may indicate that available infrastructure is unaffordable, unreliable or poorly integrated for the research, commercial and public entities requiring access.

Ghana offers a good example of what this process should cover. Its action plan assigns named institutions to assess and upgrade existing data centres, with new construction proposed only where necessary. It links this decision to reliable power aligned with national energy plans and discusses proposals to expand rural connectivity, establish solar-powered edge data centres, and provide affordable computing through a compute-as-a-utility model.[168] Rwanda also provides an example of how these decisions should be sequenced. Its National AI Policy

[166] World Bank Group, Devising a Strategic Approach to Artificial Intelligence: A Handbook for Policy Makers (2025), 52–60, https://openknowledge.worldbank.org/entities/publication/7bf93f96-1ed1-4407-a008-906ae80f3fd8

[167] African Union, Continental Artificial Intelligence Strategy, 62

[168] Ministry of Communication, Digital Technology and Innovations, Ghana, National Artificial Intelligence Strategy, 52

calls for a landscape analysis of existing computing and digital infrastructure and a national cloud readiness survey before upgrades are undertaken in response to the gaps identified.[169]

Aggregating this demand across national borders could provide a path to mobilising investment under a regional approach. Regional economic communities could support member states to expand existing infrastructure, jointly finance new computing infrastructure in countries with reliable host environments, or leverage a unified market presence to bargain for computing capacity. Several countries presenting a shared user base can distribute financial burdens, reduce the duplication of underused facilities and provide a stronger basis for attracting public, private or development finance. The African Union’s Continental Artificial Intelligence Strategy makes a case for this approach, noting that countries can benefit from economies of scale by sharing computing platforms and that regional cooperation can widen researchers’ access to computing and storage resources unavailable within their own countries.[170]

Previous investments in regional broadband infrastructure on the continent provide a useful precedent on how countries can improve affordability by aggregating demand. The World Bank’s Regional Communications Infrastructure Program combined regional connectivity with investment in national terrestrial networks and the purchase of capacity for governments, universities, schools and hospitals. These measures helped generate the traffic required to make the regional infrastructure viable while extending its benefits beyond coastal landing points.[171] The International Finance Corporation subsequently helped mobilise USD 70 million from private investors for the East African Cable System. The cable became operational in 2010 and has expanded internet access across 20 coastal and landlocked countries, while contributing to reductions in broadband costs of as much as 90%.[172]

Regional sharing does not eliminate the need for domestic infrastructure development; countries would still need adequate connectivity and reliable electricity. Starting with an assessment of national capacity and moving to regional provision would allow governments to direct domestic investment towards genuine infrastructure gaps while using their combined purchasing power to secure capacity that would be difficult to finance individually.

---

[169] Ministry of ICT and Innovation, Rwanda, The National AI Policy, 11

[170] African Union, Continental Artificial Intelligence Strategy, 56

[171] The World Bank, Program Appraisal Document for the Regional Communications Infrastructure Program, Report No. 38890-AFR (2007), 11–12, 18–19, https://documents1.worldbank.org/curated/en/179231468194359699/pdf/388900v10IDA1R20071005511.pdf.

[172] International Finance Corporation, Broadband Connectivity: Building Block for Africa’s Digital Economy (2023), 2, https://www.ifc.org/content/dam/ifc/doc/2023-delta/infra-factsheet-broadband-2023.pdf

## 4.3 Establish Delivery Channels for AI Adoption by Smallholders, MSMEs and Underserved Communities

Governments should fund existing sectoral and community delivery institutions to help smallholders, MSMEs and underserved populations adopt suitable AI-enabled tools. This includes existing agricultural extension services, MSME development agencies, cooperatives, producer organisations, business support centres and community networks. These institutions already possess sector knowledge, local presence and relationships with the groups that are underserved by national technology agencies. Some strategies already recognise the need for targeted approaches to driving AI adoption. Zimbabwe’s strategy gives particular attention to making AI tools accessible and affordable to MSMEs and proposes mobile financial services tailored to small-scale farmers, informal workers and rural communities. It also anticipates the integration of AI into the operations of existing small and medium enterprises (SMEs) , with targeted support for women- and youth-led enterprises.[173] Ghana proposes community-based digital centres, mobile-friendly programmes for rural populations and the development of AI applications for rural communities.[174]

These provisions widen the intended beneficiaries of AI policy, but they do not establish a continuing service through which users can identify an operational need, select and finance an appropriate tool, integrate it into their activities and obtain support after deployment. For example, an agriculture ministry could fund an extension service to deal with a defined problem affecting farmers with a particular crop or in a specific location. The extension service would identify the farmers or cooperatives experiencing that problem, assess whether an available AI-enabled tool is suitable and determine what would be required for its use. MSME development agencies could follow the same approach with small businesses, using their existing advisory services to identify operational problems for which an AI-enabled service may offer a practical solution. The institution responsible for coordinating the national AI strategy would provide common standards for safety and evaluation, while the agency would remain responsible for the delivery of the programme and its outcomes.

The form of financial support should also reflect the context of the beneficiaries. Tax incentives, for instance, will have limited value for informal operators and microenterprises with little taxable income or limited capacity to navigate an incentive scheme; more direct support can be offered through adoption vouchers, matching grants, cooperative purchasing and group licences, particularly when combined with advice on selecting and integrating the technology. The OECD Council’s recommendation on SME and entrepreneurship policy calls for digitalisation support that reflects the needs and level of digital maturity of the firms, providing them with the appropriate infrastructure, skills and local networks to ensure they benefit from technology diffusion.[175] For informal enterprises, the International Labour Organization’s Recommendation No. 204 advises tailored approaches and improved access to business services, finance, infrastructure, markets, technology, education and skills.[176]

[173] Ministry of ICT and Postal and Courier Services, Zimbabwe, Zimbabwe National Artificial Intelligence (AI) Strategy, 23–26

[174] Ministry of Communication, Digital Technology and Innovations, Ghana, National Artificial Intelligence Strategy, 63, 68

The Fostering Digital Villages initiative by the Food and Agriculture Organization of the United Nations illustrates how this can work in agriculture. In Malawi, Rwanda and Zimbabwe, the initiative brings agriculture ministries and local authorities together with extension officers, producer cooperatives, farmer representatives, digital champions and technology providers. By its 2025 mid-term workshop, the programme had trained extension officers and farmer representatives and organised digital fairs through which farmers could encounter available services. It was also developing an AI-enabled advisory chatbot to support extension workers in Malawi’s banana value chain and a voice-based short message service for Rwandan farmers with limited literacy or internet access.[177]

Ghana’s Digitalize for Jobs project provides an example of how such a delivery model could be structured for small enterprises. In July 2026, the Ghana Enterprises Agency issued terms of reference for a provider to support selected SMEs. The proposed service would begin with an assessment of each business’s online presence and the channels appropriate to its customers. The provider would then deploy a connected package of digital services, train the business to manage them and provide post-deployment assistance. The procurement requirements also consider account ownership, administrative handover, recurring costs and post-project support.[178] To ensure effectiveness and sustainability, the delivery channels for AI adoption should begin in selected sectors or locations and expand where an evaluation shows a measurable benefit for the users. The evaluation should also determine whether users can afford the service once initial assistance ends and whether benefits reach smaller firms, rural areas, women, persons with disabilities and other intended groups.

---

[175] OECD, ‘Recommendation of the Council on SME and Entrepreneurship Policy’, OECD/LEGAL/0473 (2022), 4–6 https://legalinstruments.oecd.org/en/instruments/OECD-LEGAL-0473

[176] International Labour Organization, ‘Transition from the Informal to the Formal Economy Recommendation, 2015 (No. 204)’ (adopted 12 June 2015), paras. 7(a), 11(j)–(l), and 24–25, https://normlex.ilo.org/dyn/nrmlx_en/f?p=NORMLEXPUB:12100:0::NO::P12100_ILO_CODE:R204

[177] Food and Agriculture Organization, ‘FAO and Partners Push for Inclusive Digital Innovation in African Agriculture at FDiVi Mid-Term Workshop’ (4 June 2025), https://www.fao.org/africa/news-stories/news-detail/fao-and-partners-push-for-inclusive-digital-innovation-in-african-agriculture-at-fdivi-mid-term-workshop/en

[178] Ghana Enterprises Agency, SME Innovation and Inclusion Programme – Digitalize for Jobs: Terms of Reference, Digital Visibility Service Provider (2026), 2–5, 7–10, https://gea.gov.gh/wp-content/uploads/2026/07/TOR-Online-Operational-and-Digital-Visibility-D4J-External.pdf

## 4.4 Require Binding Safeguards for High-Impact AI Systems

Governments should establish binding safeguards in legislation for AI systems that make or materially inform decisions affecting a person’s rights, legal position, personal safety or access to essential services. Responsible AI principles feature prominently across the strategies reviewed but are rarely translated into legally enforceable instruments. These safeguards could be established through dedicated AI legislation or amendments to data protection or consumer protection laws that establish the rights of affected people and bind institutions developing and using AI systems and private providers in regulated sectors. Egypt’s national AI strategy, for example, proposes legislation that establishes legal limitations on high-risk and prohibited AI and oversight of AI decision-making to reduce algorithmic prejudice and bias.[179] Section 71 of South Africa’s Protection of Personal Information Act also restricts certain solely automated decisions producing legal or substantial effects and requires protective measures where exceptions apply.[180]

The African Commission on Human and Peoples’ Rights calls on states to ensure that AI development and use are compatible with the African Charter and guided by human dignity, privacy, equality, non-discrimination, inclusion, safety, fairness, transparency and accountability.[181] The classification of AI systems as high impact should depend on the consequences of the system’s use, and stronger requirements should apply where AI influences decisions about public benefits, employment, credit, biometric identification or other activities capable of significantly affecting an individual’s life. In addition to that, before the acquisition or deployment of AI systems by public institutions, they should be required to establish the purpose and legal basis for using the system and examine the people likely to be affected, the suitability of the data and the system’s performance under the conditions in which it will operate and identify foreseeable harms and how they can be mitigated. People affected by high-impact decisions should be informed when AI has played a material role and be able to request human review or a reconsideration of the decision made. UNESCO’s AI Ethical Impact Assessment provides a method for examining the effects of a system before and during its use.[182]

---

[179] National Council for Artificial Intelligence, Egypt, Egypt National Artificial Intelligence Strategy: Second Edition, 47–48

[180] The Presidency, Republic of South Africa, Protection of Personal Information Act 4 of 2013 (2013), sec. 71, https://www.gov.za/sites/default/files/gcis_document/201409/3706726-11act4of2013protectionofpersonalinforcorrect.pdf

[181] African Commission on Human and Peoples’ Rights, ‘Resolution on the Need to Undertake a Study on Human and Peoples’ Rights and Artificial Intelligence (AI), Robotics and Other New and Emerging Technologies in Africa’, ACHPR/Res. 473 (EXT.OS/XXXI) 2021 (25 February 2021), paras. 1, 3–4, and 6, https://achpr.au.int/en/adopted-resolutions/473-resolution-need-undertake-study-human-and-peoples-rights-and-art

[182] UNESCO, ‘Ethical Impact Assessment: A Tool of the Recommendation on the Ethics of Artificial Intelligence’ (2023), https://www.unesco.org/ethics-ai/en/eia

## 4.5 Design AI Skilling Programmes as regards Labour-Market Demand

Governments should base publicly supported AI training on periodically updated evidence of labour market and public sector demand. In each country, the institution responsible for labour market and skills planning should lead the assessment, working with education and digital policy institutions and with institutions in other sectors in which AI adoption is expected. The assessment should include both occupational and vacancy data with evidence from employers and workers, sector-development plans and the pipeline of planned public technology projects, including projected demand from emerging occupations, unmet demand or changes anticipated within the informal economy. The assessment should also consider both present shortages and the functions that institutions and firms expect to require over the period covered by the strategy.

The outcome of the labour-market demand assessment should be translated into competency profiles that specify the tasks a person is expected to perform in a role, the technical and non-technical capabilities required and the level at which those capabilities should be demonstrated. Education and qualifications authorities should use these profiles to revise curricula, occupational standards and assessment requirements within existing systems of higher education and of technical and vocational education and training. This would prevent different forms of AI training from being combined within a single national target. Broad AI literacy training should be distinct from specialist skills required for developing AI systems or sector-specific skills required from a health worker or agricultural adviser using an AI-enabled service within an existing occupation. The African Union’s Continental Artificial Intelligence Strategy supports this differentiated approach. It calls on member states to assess their AI skills needs and the implications of AI for African labour markets, while distinguishing between the capabilities required in education, the workforce and specialist fields such as machine learning, data science and AI ethics. It also recognises that educators, civil servants, parliamentarians, diplomats and journalists require training suited to their respective responsibilities.[183]

Rwanda provides an example of how this can be implemented in practice. Its National AI Policy calls for an assessment of the country’s AI skills gap, tied to professional training for existing workers, and incentives for employers to support reskilling and industry-led apprenticeships. Although not-AI specific, Rwanda’s Priority Skills for Growth programme also used labour market information, graduate tracer studies and direct employer participation to develop 46 competency-based programmes in priority sectors. A World Bank report shows that 82% of almost 24,000 graduates from the short-term training and upskilling programmes were employed or self-employed within nine months.

---

[183] African Union, Continental Artificial Intelligence Strategy, 48–50

[184] Ministry of ICT and Innovation, Rwanda, The National AI Policy, 17–20

[185] The World Bank, ‘Rwanda’s Skills Training Delivers Jobs and Opportunity for Youth’ (23 February 2026), https://www.worldbank.org/en/results/2026/02/23/rwanda-s-skills-training-delivers-jobs-and-opportunity-for-youth

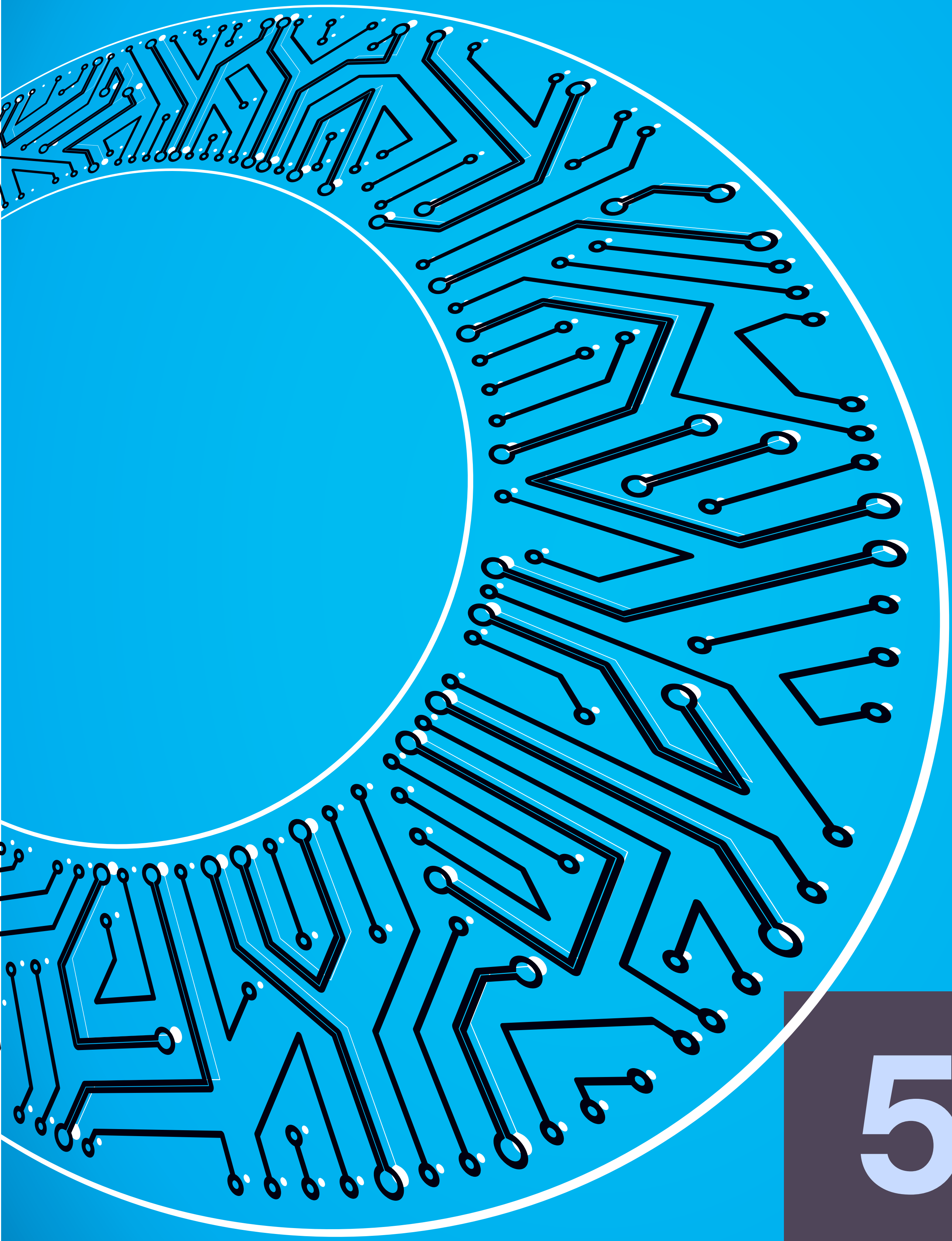

# 5 Conclusion

The adoption of national AI strategies marks an important change in Africa’s technology policy landscape. Governments are increasingly defining how they intend to develop AI capabilities, leverage AI to advance national priorities and govern the impacts of the technology. Across the 16 strategy documents reviewed, there is broad agreement on the importance of data and digital infrastructure, economic development, research and innovation, responsible governance and human capital. However, while some strategies connect commitments to responsible institutions, financing, timelines and measurable outcomes, others provide unclear operating arrangements and leave significant questions about implementation.

The central finding of this report is a persistent gap between the scale of national ambitions and the systems required to deliver these outcomes. While governments have made substantial commitments to infrastructure, research, skills and ethics, many of these plans depend on insufficiently defined institutional arrangements. The strategies also give limited attention to how the different parts of the AI policy agenda will work together, and individual policy components are often treated in isolation. Without a cohesive framework, it remains unclear how investments in national capacity will successfully transition into practical, long-term use across public services, commercial firms and broader society.

To close this gap, governments must convert broad AI ambitions into concrete, targeted actions. Future infrastructure investment must align with proven national needs and transparent access frameworks, using regional networks to sustain highly specialised facilities. Economic frameworks should prioritise widespread technology adoption among public institutions, established enterprises, smallholders and informal workers, shifting away from a policy focus that centres primarily on tech developers and AI start-ups. To ensure long-term viability, research programmes need recurrent funding and clear pipelines to deployment, while international agreements must clearly stipulate domestic retention of data, knowledge, infrastructure and technology rights. Furthermore, skills programmes must target real-world workforce gaps, and ethical AI standards must carry enforceable penalties and remedies.

These structural decisions will impact how underserved groups, including women, rural populations and persons with disabilities, can also benefit from AI systems. Inclusion requires reducing the barriers that limit meaningful participation and measuring the distribution of outcomes. Ultimately, meaningful progress must be measured through tangible outcomes. This requires verifying that public AI commitments receive adequate funding and are implemented, and that research and training yield capabilities that firms and public institutions can deploy. It also requires assessing whether AI tangibly improves public services and commercial productivity, while ensuring affected individuals or communities have clear pathways to protection and remedy. The value of Africa’s national AI strategies will depend on whether they enable African institutions and communities to shape how AI is developed and used, and to retain the economic and social value it creates.